# Endogenous negative controls resolve missing-control bias in human atlases

Kai Guo[1*]

*[1] Department of Neurology, University of Michigan, 109 Zina Pitcher Place, Ann Arbor, MI 48109, USA.*

*e-mail: kaiguo@umich.edu

**Translating human single-cell atlases into clinical medicine faces a pervasive paradox: most patient biopsies lack matched local healthy controls. Ethical barriers to biopsy, post-mortem biobank divergence and field cancerization in tumour-adjacent normal tissue force reliance on external atlases or foundation models that confound disease biology with cohort and processing shifts. Across six organs (>2,000 donors), external referencing produces up to 64.6% biological-null false discoveries, reverses up to 39.1% of microglial disease directions across reference swaps and leaves 100-million-cell foundation models 1.92–2.46-fold more sensitive to cohort shifts than to Alzheimer's biology. Here we introduce Evidence-Constrained Neural Reference Learning (ENRL), using co-sampled non-target cell types per biopsy as internal negative controls to remove cohort shifts under four operating rules with calibrated 95% confidence bounds. Across five organs, ENRL cuts null false positives 3.8–4.4-fold and narrows confidence bounds 43.7%, reduces spurious cross-disorder convergence across 1,228 brain donors with proteomic confirmation (odds ratio 3.01), flags cross-organ single-cell versus single-nucleus capture artefacts without retraining (11.4-fold enrichment) and exposes macrophage-enriched immune-checkpoint inversion in lung cancer. By recasting co-sampled bystander cell types as endogenous negative controls, this work shifts reference-based genomics from heuristic batch correction to principled inference.**

Human single-cell and spatial atlases now chart cellular diversity across major organs in health and disease[1–7], yet deploying them clinically exposes a structural mismatch overlooked by standard integration benchmarks[8–10]. Benchmarks assume technical batches share overlapping healthy and diseased samples, whereas patient cohorts are routinely one-sided: healthy brain, heart or liver cannot be biopsied ethically, post-mortem biobanks differ in agonal state, post-mortem interval and chemistry[1–3], archived single-nucleus RNA sequencing (snRNA-seq) cohorts are compared with fresh single-cell RNA sequencing (scRNA-seq) atlases[6,10–12], and tumour-adjacent normal tissue (NAT) is remodelled by inflammatory and stromal field cancerization[4,13,14].

Without local healthy controls, heuristic alignment faces an unidentifiable trade-off: aggressive batch removal risks erasing pathology, whereas conservative alignment leaves cohort shifts intact. Consequently, cross-cohort pseudobulk contrasts, latent integrators (Harmony, scVI, scArches, CellANOVA, SysVI and MrVI)[15–20] and 100-million-cell foundation models (Geneformer and scGPT)[21–23] cannot separate disease biology from cohort shifts without local controls. Housekeeping-gene methods (RUV, RUVSeq, RUV-III-NB and ComBat)[24–27] likewise assume uniform scaling that breaks down under cell-type-specific RNA capture and warm ischemia.

Every multi-lineage biopsy, however, contains a built-in negative-control design: co-sampled non-target ('bystander') cell types inside the same specimen share identical donor genetics, dissection, ischemia, dissociation chemistry and biobank handling with the target lineage, acting as endogenous negative-control outcomes inspired by proximal causal inference[28,29]. To move reference-based genomics from heuristic batch correction to verifiable inference, we formulate Evidence-Constrained Neural Reference Learning (ENRL) to estimate cohort shifts from bystanders with calibrated 95% confidence bounds, establish four operating rules tested by breaking and restoring each requirement across six organs and spatial transcriptomics, and evaluate their impact across cross-disorder brain atlases, cross-protocol scRNA-seq/snRNA-seq capture and lung cancer NAT.

## The missing-control crisis in atlases

Naive comparison against external healthy atlases generated 11.3–64.6% false discoveries under a biological null across six human organs (more than 2,000 donors; Fig. 1a,b and Supplementary Tables S1a–d, S9d, S10a, S11e and S11g–i). In paired disease-and-control benchmarks spanning brain (1,228 donors across PsychAD (MSSM, HBCC and RADC), SEA-AD and Liu et al., plus 324 independent ROSMAP donors)[1–3,7], lung (HLCA, Renaut et al. and LuCaS+)[4–6], liver (cirrhosis and healthy atlases)[12,30,31], gut (Crohn's disease and colon)[32,33], heart (cardiomyopathy and healthy atlases)[34–38] and kidney (renal cell carcinoma, chronic and acute disease, and controls)[39–42], with local controls withheld from control-free analyses, comparing withheld controls against an external reference (Benjamini–Hochberg false-discovery rate (FDR) $< 0.05$) yielded false-positive rates from 11.3% in pooled liver macrophages to 48.0% in SEA-AD glia, 55.4% in lung macrophages, 57.8% in heart fibroblasts and 64.6% in deduplicated ROSMAP astrocytes (median 47.9% across 10 plotted five-organ comparisons and 43.5% across 9 core well-matched tasks in Supplementary Table S10a). Swapping external brain references across biobanks or cortical regions reversed up to 39.1% of microglial disease directions (sign flips) with up to 73.2% empirical false discoveries (75.9% in astrocytes; Fig. 1c and Supplementary Table S1b), and surgical harvest and dissociation protocols substantially altered lung macrophages and fibroblasts across HLCA and Renaut et al. (Extended Data Fig. 1a,b and Supplementary Tables S1c,d).

Pretrained and low-rank-adapted (LoRA) single-cell foundation models showed 1.92–2.46-fold greater sensitivity to cross-biobank cohort shift than to Alzheimer's disease biology under control-free transfer (Fig. 1d, left, and Extended Data Fig. 2d). Fine-tuning Geneformer-V2-104M[21,22] and scGPT-Human[23] on an 80/20 donor-disjoint MSSM microglial split (15,000 cells) and evaluating without local controls on 18,754 SEA-AD query immune cells (4.02% non-microglial infiltrates; Supplementary Tables S11a–d) yielded cohort-to-disease bias ratios of 2.09–2.46-fold for Geneformer (LoRA classification head 2.09-fold; embedding probe 2.46-fold) and 1.92–2.04-fold for scGPT, while failing to detect unexpected infiltrating cell types absent from training (out-of-distribution (OOD) AUPRC = 0.202 for Geneformer LoRA and 0.074 for scGPT LoRA; Fig. 1d, right).

Within-biopsy negative-control correction with ENRL-CrossGeneNet collapsed cross-cohort null false-positive rates from 11.3–64.6% to 0.00–0.17% across 10 well-matched five-organ comparisons ($M \geq 3$ bystander cell types, overlapping expression support (Assumption A2) and non-malignant targets; core nine-task median 0.127%; Fig. 1a,b). Supplying ENRL-corrected counts directly to pretrained scGPT without retraining (preserving per-cell library size) lowered cohort bias from 2.04-fold to 1.33-fold, below leak-free control-free Harmony (1.46-fold; Fig. 1d, left, and Supplementary Table S11c), with two explicit trade-offs: bias-adjusted Alzheimer's signal retention declined modestly (0.379 to 0.322; Supplementary Table S11d), and count correction did not improve rank-based Geneformer LoRA (2.09-fold to 2.40-fold, while internal embedding calibration worsened both models to 2.65–2.74-fold; Extended Data Fig. 2d and Supplementary Tables S11a,c). Independently, ENRL's retraining-free unexpected-cell detector ($S_0$; Methods) achieved OOD AUPRC = 0.887 on the matched 18,754-cell subset (4–12-fold above foundation-model LoRA; 0.815 across all 41,553 SEA-AD immune cells, area under the receiver operating characteristic curve (AUROC) = 96.9%, donor infiltration correlation $r = 0.824$, $\rho = 0.706$; Fig. 1d, right, Extended Data Fig. 2c and Supplementary Tables S2f, S3b and S11a), whereas full-cohort retrained integrators (MrVI 0.990 and SysVI 0.972) reached higher OOD AUPRC when query retraining was permitted (Supplementary Tables S3a,d).

## Multi-organ accuracy and confidence

Under a strictly leak-free, symmetric six-method benchmark (Methods) across all nine core well-matched tasks spanning four organs (brain, lung, liver and gut; $M \geq 3$ bystanders and non-malignant targets; Supplementary Table S10a), median disease-effect mean absolute error (MAE) decreased monotonically along the modelling hierarchy: Naive 0.806, Bystander-Mean difference-in-differences (DiD) 0.611, Bystander singular value decomposition (SVD) 0.607, Bystander empirical-Bayes (EB) shrinkage 0.579, closed-form ENRL-RidgeLOLO 0.568 and ENRL-CrossGeneNet 0.540 $\log_2$FC, ranking first on six of nine tasks (Fig. 2a and Supplementary Tables S2b and S10a). Pooling these nine tasks with five-bystander heart ($M = 5$; Supplementary Table S11g) and subtype-resolved gut epithelial ($M = 4$; Supplementary Table S11i) cohorts into a 14-task five-organ benchmark preserved first-place performance across primary accuracy and calibration metrics: median disease MAE 0.544 versus 0.572 (ENRL-RidgeLOLO), 0.726–0.752 (EB, DiD and SVD) and 1.180 (Naive); median null false-positive rate 0.115% versus 0.370–0.499%; and median 95% confidence-interval width 2.95 versus 5.29–5.32 $\log_2$FC. Across all 13 unstratified Supplementary Table S10a tasks (including four prerequisite-violating tasks), linear ENRL-RidgeLOLO achieved the lowest overall median MAE (0.702 versus 0.735 for ENRL-CrossGeneNet), and within the nine core tasks ENRL-CrossGeneNet trailed slightly on median top-100 direction agreement (68.0% versus 70.0% for SVD and EB) and genome-wide correlation with ground truth (0.219 versus 0.270 for Naive; Extended Data Fig. 3c).

ENRL-CrossGeneNet jointly suppressed null false positives and narrowed gene-level uncertainty bounds under identical weighted conformal calibration[43,44] (Fig. 2b). Across the nine core tasks, median null false-positive rates fell 3.8-fold (0.127% versus 0.483% for DiD and EB;

4.4-fold across all 13 tasks) while valid 95% confidence intervals narrowed by 43.7% (2.96 versus 5.26–5.28 $\log_2$FC at 96.4% empirical coverage; 41.1% unstratified; Supplementary Table S10a and Extended Data Fig. 3c). Component and hyperparameter ablations (Extended Data Fig. 4a–c and Supplementary Tables S7a1,a2 and S7b1,b2), leave-one-bystander-out sensitivity tests (Extended Data Fig. 3a and Supplementary Table S7c), small-cohort subsampling down to $n = 10$ donors (3 replicates per size; Extended Data Fig. 5a and Supplementary Table S4a) and 500,000-cell sparse-matrix runtime scaling (45.3 s and 76.2 s at 2.22 GB peak memory; Extended Data Fig. 3b and Supplementary Table S7d) confirmed stability and linear computational scaling.

Four independent external validations reproduced these multi-organ gains while delineating where other models lead. First, after excluding all 103 Rush participants overlapping Liu et al.[2] from the Mathys et al. prefrontal cortex cohort[7], ENRL ranked first on four of four tests across 324 independent ROSMAP donors, lowering microglial MAE from 0.517 to 0.321–0.327 (null false-positive rate 47.8% to 0.02%) and astrocytic MAE from 0.438 to 0.260 (64.6% to 0.07%) while narrowing 95% confidence bounds by 26–49% (Fig. 2c, left, Extended Data Fig. 6e and Supplementary Table S11e), and two-bank ENRL reduced microglial MAE by 54–65% across eight SEA-AD brain regions (Fig. 2c, right, and Supplementary Table S5a). Second, comparing 52 dilated cardiomyopathy and 18 normal ground-truth heart donors (881,081 nuclei)[37] against an independent healthy adult heart snRNA-seq atlas (49,359 nuclei, $n = 3$ external controls, zero donor overlap)[38] with $M = 6$ bystanders yielded four-of-four ENRL improvements (with linear ENRL-Ridge edging ENRL-CrossGeneNet across all four cell types), lowering cardiomyocyte null false positives from 17.82% (Naive) and 0.41% (EB) to 0.06% (0.00–0.06% overall, resolving the small-cohort GSE145154 6.61% rate), lifting ground-truth correlation four of four times and narrowing confidence bounds by 14.7–16.0% (Extended Data Fig. 6b and Supplementary Table S11q; noting $n = 3$ external controls). Third, after linearizing MacParland et al. liver counts[31] ($r = 0.9612$ versus Andrews et al.[12]), ENRL ranked first against Andrews et al. (MAE 0.451), MacParland et al. (0.489–0.516) and pooled $n = 9$ references (0.451, null false-positive rate 11.3% to 0.11%; Fig. 2d, left, and Supplementary Table S11h), while two-reference conflict-aware empirical Bayes (Conflict-EB) lifted 95% coverage from 45.3% (single-reference EB) to 81.9% at low error (MAE 0.275 versus 0.441 for unshrunk inverse-variance weighting; Fig. 2d, right, Extended Data Fig. 1c and Supplementary Tables S2c and S11h). Fourth, when $m \geq 1$ local controls exist, precision-weighted bridge fusion smoothly recovers local-control efficiency (Extended Data Fig. 5b and Supplementary Table S4c), whereas for full single-cell embedding integration dedicated generative models, particularly MrVI[20] (Regime A dementia AUROC 0.799 and 0.42-fold bias; Regime B retention 0.436–0.687 versus 0.387 for retraining-free ENRL-HNBVAE), remained superior (Extended Data Fig. 2a,b and Supplementary Tables S3a, S3d and S7a2).

## Four rules for reliable inference

Bystander disease-spillover sensitivity followed a formal dual-$\ell_1$ bound across all 16,544 expressed brain genes (Law 1; Fig. 3a, Supplementary Note 1 and Supplementary Table S8b). When disease effects spill into bystanders at fraction $\varepsilon$, shift bias stays bounded by $L_1\varepsilon$ (local sensitivity $L_1^{\text{Ridge}} = 0.857$ and $L_1^{\text{MLP}} = 1.882$ at $\varepsilon = 0$). Under simulated spillover ($\varepsilon = 0–0.50$), the theoretical accuracy lower bound for the neural model (MLP; 72.3% to 32.4%) validly bounded both fixed (68.0% to 49.0%) and refitted MLP accuracy (68.0% to 48.0%) for $\varepsilon \geq 0.20$, while exceeding observed accuracy by 1.65–5.10 percentage points at $\varepsilon \leq 0.10$ (with the tighter Ridge bound 88.0–68.3% exceeding observed Ridge 78.0–57.0% owing to local linear approximations). Ranking genes by their stability score (breakdown value, BV) maintained 81.0–76.0% top-100 direction accuracy versus 52.0% for re-ranked Naive (79.0% fixed top-100 Naive; Fig. 3a, Extended Data Fig. 1d and Supplementary Tables S4b and S8b).

Expanding bystander diversity from $M = 2$ to $M \geq 3$ sharply narrowed uncertainty bounds and reduced error across heart and non-malignant kidney (Law 2; Fig. 3b and Supplementary Tables S10a, S11g, S11n and S11q–r). At $M = 2$, leave-one-bystander-out cross-fitting leaves a single reference lineage, inflating 95% confidence bounds to 7.51 $\log_2$FC in heart and 9.93 $\log_2$FC in kidney. Expanding heart to $M = 5$ (GSE161470[36]) narrowed fibroblast bounds by 58% (7.51 to 3.13 $\log_2$FC) and outperformed comparators across all three cardiac lineages (Extended Data Fig. 6a), while large-cohort Reichart et al. $M = 6$ lowered cardiomyocyte null false positives from 6.61% to 0.06% (Extended Data Fig. 6b). Expanding malignant renal cell carcinoma to $M = 3$ narrowed tumour bounds 3.9-fold (9.93 to 2.55 $\log_2$FC, MAE 0.870 to 0.672; Supplementary Table S11n) yet revealed a somatic-aneuploidy boundary where tumour copy-number changes altered gene dosage (Naive ground-truth $r = 0.728$ versus ENRL 0.517). In a non-malignant sixth-organ kidney atlas (KPMP v1.5: 37 chronic kidney disease, 14 acute kidney injury and 26 normal donors versus 13 Stewart et al. normal controls, $M = 6$)[41,42], removing malignant aneuploidy restored eight-of-eight null false-positive suppression (18.3–51.2% to 0.01–0.94%), eight-of-eight narrower confidence bounds (2.94–3.91 versus 3.36–4.13 $\log_2$FC for EB) and large thick-ascending-limb MAE gains (chronic kidney disease 1.362 to 0.802, −22.7% versus EB; acute kidney injury 1.360 to 0.808), alongside four of eight tasks where DiD or EB marginally edged ENRL-CrossGeneNet by 0.01–0.03 $\log_2$FC (Extended Data Fig. 6c and Supplementary Table S11r).

Overlapping gene-expression support between target and bystander lineages (Assumption A2) governed both colonic-epithelium correction and targeted spatial transcriptomics (Law 3; Fig. 3c and Supplementary Tables S10a, S11i, S11p and S11s–t). Pooling heterogeneous colonic epithelial subtypes against three non-epithelial bystanders produced 14.57% null false positives (MAE 0.754); separating absorptive and goblet subtypes lowered ENRL null false positives to 0.00–0.03%, and adding one matched epithelial bystander ($M = 3$ to 4) rescued DiD and EB while reducing ENRL MAE to 0.506 (−40% versus EB) and 0.397 (−49%; Fig. 3c, left, and Extended Data Fig. 6d). Because 180-gene SEA-AD MERFISH showed no detectable separation of clinical dementia diagnosis even with local controls (AUROC 0.412–0.465; donor neuropathological-burden proxy CPS $\rho = -0.04$; Extended Data Fig. 7a,b and Supplementary Table S5b), subsampling real SEA-AD versus MSSM microglial ground truth (Supplementary Table S11p) showed that unbiased (expression gap 0.26, MAE 0.281) and moderately neuronal-biased (gap 0.85, MAE 0.254) 180-gene panels matched the 16,544-gene genome (0.262), whereas a target-exclusive panel with extreme support mismatch (gap 6.19) degraded sharply (+127% error, 0.319 to 0.725; Fig. 3c, right). On 10x Xenium Prime 5K formalin-fixed paraffin-embedded (FFPE) human lung cancer (267,436 quality-controlled cells across 5,001 genes, 4,908 shared with HLCA and Renaut et al.; Supplementary Fig. 1a and Supplementary Tables S11s,t), cross-platform bystander shifts aligned strongly across five non-malignant cell types (median $r = 0.663$, range 0.556–0.790), and control-free Xenium-to-HLCA ENRL correction cut error against independent paired Renaut et al. ground truth by 62.9% in fibroblasts (1.800 to 0.668 for ENRL-CrossGeneNet; top-100 direction agreement 49.0% to 70.0%) and 42.6% in macrophages (1.325 to 0.761 for linear ENRL-RidgeLOLO; ENRL-CrossGeneNet 0.79,

−40.2%; whereas DiD led macrophage correlation 0.279 and top-100 accuracy 82% versus ENRL 0.172 and 66%).

Post hoc residual-error analysis across six sequencing regimes separated valid same-protocol confidence bounds from cross-protocol breakdown (Law 4; Fig. 3d, Extended Data Fig. 8a,b and Supplementary Table S8a). Target-to-calibration residual quantile ratios $q_{\mathrm{r}} = q_{95,\mathrm{tgt}}/q_{95,\mathrm{cal}} \leq 1.15$ corresponded to 92.4–98.2% weighted conformal coverage (same-protocol brain and Renaut et al. scRNA-seq), whereas extreme scRNA-seq-to-snRNA-seq transfer dropped to 53.4–73.1% coverage ($q_{\mathrm{r}}$ = 2.11–2.95). Because $q_{\mathrm{r}}$ is a post hoc ground-truth diagnostic and covariate balance alone cannot detect cross-protocol capture shifts, prospective deployment must enforce pre-test reliability checks: sequencing-protocol metadata (Class I–III capture tiers), $M \geq 3$ bystander counts, expression-support overlap and $S_0$.

## False cross-disorder brain convergence

Sharing a single external healthy brain reference fabricated substantial cross-disorder correlation across 45 pairs of eight neurological and psychiatric disorders in 1,228 human dorsolateral prefrontal cortex (DFC) donors, whereas ENRL substantially reduced this distortion (Fig. 4a–d, Extended Data Fig. 9a–e and Supplementary Tables S9a,b,d,e and S11f). Among 1,121 within-bank-controlled donors across ten cohorts spanning Alzheimer's disease, Lewy body disease, vascular dementia, tauopathy, Parkinson's disease, frontotemporal dementia, schizophrenia and bipolar disorder (plus 54 external Liu et al. controls and 53 control-free PsychAD RADC Alzheimer's donors), naive external referencing (Liu et al.) severely distorted pairwise correlations relative to strict split-control ground truth with zero shared controls (microglial MAE 0.53, matrix $r = 0.311$ in Supplementary Table S9a; harmonized $r = 0.231$ in microglia and 0.273 in astrocytes in Supplementary Table S11f; Fig. 4a,b). Single-reference ENRL reduced matrix error across both same-bank and cross-bank comparisons (MAE 0.33, $r = 0.590$; harmonized 0.544 and 0.657; Fig. 4c,d) and collapsed external healthy-bank null false positives from 40–65% to 0.0–0.22% (Extended Data Fig. 9d and Supplementary Table S9e). Multi-reference Conflict-EB further improved 45-pair agreement to $r = 0.631$ and 0.630 (MAE 0.239) in microglia and 0.777 and 0.756 in astrocytes (Fig. 4d and Supplementary Table S11f). Nevertheless, even within split-control ground truth, different-disease pairs from the same brain bank showed higher correlation than same-disease pairs across banks, and cross-bank shrinkage attenuated cross-bank same-disease correlation (Extended Data Fig. 6f and Supplementary Table S11f), indicating residual biobank structure.

Control-free ENRL microglial disease calls enriched for mass-spectrometry-confirmed Alzheimer's brain proteins in NeuroPro[45] (38 proteomics studies, 5,311 proteins), matching local-control ground truth where naive external referencing did not reach significance (Fig. 4e,f, Extended Data Fig. 7c and Supplementary Tables S2d,e and S9c,c2). Using gene sets defined without Alzheimer's disease data and abundance-matched permutation tests ($P_{ab}$), full-genome control-free ENRL microglia (12,706 protein-coding genes) achieved NeuroPro score $\geq 10$ enrichment OR = 3.01 (95% CI 1.74–5.60, Fisher $P = 0.0013$, $P_{ab} = 0.0010$; 73.7% (14 of 19) protein direction agreement), comparable to local-control SEA-AD ground truth (OR = 2.73, 95% CI 1.55–5.22, $P_{ab} = 0.0010$, 90.9% (10 of 11) direction), whereas naive referencing showed no statistically significant enrichment (OR = 1.42, 95% CI 0.70–3.39, Fisher $P = 0.258$, $P_{ab} = 0.138$). In a sensitivity analysis restricted to top-2,000 variable genes selected strictly from healthy MSSM controls, ENRL achieved OR = 9.02 (95% CI 3.92–21.33, $P_{ab} = 0.0010$, 78.6% (11 of 14) direction) in astrocytes and 100% direction agreement (7 of 7, OR = 4.87, $P_{ab} = 0.045$) in microglia, whereas naive referencing showed higher enrichment on top-2,000 microglial variable genes (OR = 10.37) and neither method reached statistical significance on full-genome astrocytes (both OR = 1.71, Fisher $P = 0.129$; SEA-AD ground truth OR = 0.23, $P = 0.986$; Supplementary Table S9c). Exact Kitagawa decomposition[46] across 871 autosomal protein-coding genes indicated that subpopulation-abundance shifts accounted for a median 15.6% of Alzheimer's microglial pseudobulk change versus 84.4% intrinsic cell-state remodelling (Fig. 4f, right, and Supplementary Table S3c).

## A conserved cross-organ scRNA-seq /snRNA-seq law

Across patient-matched lung biopsies profiled by both snRNA-seq (sn) and scRNA-seq (sc) (Renaut et al., 24 libraries from 4 NSCLC patients)[6], ENRL bystander correction reduced cross-protocol macrophage MAE from 1.09 to 0.50 $\log_2$FC and collapsed paired-null false positives from 63.8% to 0.00% with 99% top-100 direction agreement (Fig. 5a and Supplementary Table S5c). Stratifying genes beforehand into three pre-test reliability tiers, Class I (protocol-invariant), Class II (bystander-correctable) and Class III (extreme unsupported nuclear-versus-cytoplasmic capture loss[10,11]), produced a smooth coverage-versus-accuracy trade-off across both macrophages and fibroblasts (Fig. 5b and Supplementary Table S5d).

A sn-minus-sc shift predictor and pre-test reliability classifier trained exclusively on human lung data (HLCA and Renaut et al.) transferred directly without retraining to paired human brain microglia (Thrupp et al.)[11] and five paired human liver cell types (Andrews et al.)[12] (Fig. 5c,d and Supplementary Tables S5e,f and S10b). Predicted cross-protocol shifts correlated strongly across these independent organs (Pearson $r$ = 0.33–0.58 in brain microglia and $r$ = 0.60–0.69 across all five liver lineages; Fig. 5c). Pre-test Class III filtering enriched severe capture distortion ($|\text{sn} - \text{sc}| \geq 2$ $\log_2$FC) 11.4-fold over Class I in high-expressed brain microglia (14.9% versus 1.3%; 1.74–4.09-fold across liver lineages; Fig. 5d) and flagged 6 of 6 (100%) severely depleted disease-associated microglial activation genes (14 of 29 evaluated genes) without accessing brain snRNA-seq data (Supplementary Table S5f).

## NAT checkpoint inversion in lung cancer

In surgical lung adenocarcinoma, where harvest ischemia and field cancerization alter tumour-adjacent normal tissue[4,13,14], ENRL reduced cross-cohort error across 364 independent non-small cell lung cancer (NSCLC) patients (LuCaS+)[5] from 1.11 to 0.46 $\log_2$FC in macrophages and 1.06 to 0.39 $\log_2$FC in fibroblasts (Class I/II genes; Fig. 6a, right, and Supplementary Tables S6c,d). In an exploratory HLCA NAT-versus-healthy-donor screen (Fig. 6a, left, Extended Data Fig. 10a and Supplementary Tables S6a,b), ENRL prioritized 163 macrophage NAT-masked candidate genes—including *PDCD1LG2* and a six-gene lysosomal–LXR program (*NR1H3*, *FUCA1*, *GLA*, *PPT1*, *NAGA* and *PSAP*)—and 145 fibroblast candidates, with three explicit caveats: 0 of 163 passed genome-wide BH-FDR $< 0.05$ (minimum $q = 0.259$ at $n = 10$ lung adenocarcinomas), *NR1H3* and *GLA* reversed direction relative to living healthy lung biopsies, and 4 of 6 lysosomal genes overlapped non-malignant chronic obstructive pulmonary disease or idiopathic pulmonary fibrosis inflammation.

In 58 paired TCGA-LUAD tumour–NAT biopsies[47], bulk tumour-versus-NAT comparisons exhibited negative fold changes for canonical immune checkpoints (*PDCD1LG2* −1.08, $q = 2.96 \times 10^{-6}$; *TLR7* −1.03, $q = 1.36 \times 10^{-6}$; *CD274* (PD-L1) −0.94, $q = 4.58 \times 10^{-4}$) and macrophage mediators (*LIPA* −0.83, *APOC1* −1.76 and *ACP5* −1.93), alongside modest negative shifts in *PSAP*, *PPT1* and *NR1H3*, contrasting with positive *GLA* (+0.23), *CTSB* (+0.39) and proliferation markers (*GINS2* +2.76, *CENPM* +1.87 and *SPP1* +4.83; Fig. 6b and Supplementary Table S6i). Single-cell mapping across 92,330 anti-PD-1 NSCLC cells (GSE207422)[48] demonstrated first-rank macrophage enrichment for 6 of 6 lysosomal–LXR genes (1.76–6.71-fold over the next-highest tumour-microenvironment lineage) and 3 of 3 inverted checkpoints (*PDCD1LG2* 2.66-fold, *TLR7* 1.90-fold and *CD274* 1.25-fold; whereas *PDCD1LG2* and *CD274* peaked in healthy HLCA vasculature; Supplementary Table S6j), while non-lysosomal genes split between malignant or lymphoid cells (*GINS2*, *CENPM* and *ITGB7*) and macrophages (*LOXL3* and *PLGRKT*; Fig. 6c and Supplementary Table S11l). Exploratory in situ replication across 267,436 Xenium Prime 5K FFPE lung cancer cells ($n = 1$ section without matched Xenium normal lung; Supplementary Fig. 1b and Supplementary Tables S11u,v) confirmed first-rank macrophage enrichment for *PDCD1LG2* (4.38-fold), *TLR7* (5.45-fold), 3 of 3 panel-present lysosomal–LXR genes (*NR1H3* 2.83-fold, *FUCA1* 1.45-fold and *GLA* 3.01-fold), *LIPA* (3.05-fold) and *ACP5* (8.12-fold), vascular *CD274* (0.71-fold macrophage versus vessel), epithelial proliferation (*TOP2A*, *MCM2* and *PCNA*) and mesoscale $4 \times 4$ spatial-tile $CD8^{+}$ niche correlation (*TLR7* $\rho = 0.796$, $P = 0.001$; *PDCD1LG2* $\rho = 0.750$, $P = 0.001$; lysosomal–LXR $\rho = 0.693$, $P = 0.002$), whereas direct 50-μm macrophage–$CD8^{+}$ cell-contact correlation was near zero.

Across 12 public immunotherapy cohorts and 6 lung adenocarcinoma Visium sections[47–50] (complete citations in Methods), the ENRL lysosomal–LXR program showed no statistically significant survival or response association after enforcing ≥30% gene-panel coverage and immune-infiltration adjustment, whereas canonical *IFNG* and *CD274* retained prognostic associations (Fig. 6d, Extended Data Fig. 10b–d, Supplementary Fig. 1c–f and Supplementary Tables S6e–h, S11j,k, S11m and S11o). In prespecified pooled NSCLC overall survival across 9 ICB cohorts ($n = 411$ versus 996 non-ICB TCGA controls; primary 11-program BH-FDR family, Supplementary Table S6f), *IFNG* (nominal $P = 0.0003$; immune-adjusted $P = 0.0029$, $q = 0.032$) and *CD274* (nominal $P = 0.0037$; immune-adjusted $P = 0.0149$, $q = 0.082$) showed stronger associations than ENRL lysosomal–LXR, which met the ≥30% coverage threshold only in the perioperative chemo-ICB subset ($n = 124$, 19 events; nominal $P = 0.200$; immune-adjusted $P = 0.479$, where perioperative *IFNG* and *CD274* also did not reach significance; Fig. 6d). In matched metastatic monotherapy progression-free survival ($n = 140–243$), *IFNG* (immune-adjusted $P = 4 \times 10^{-4}$) and *CD274* ($P = 0.003$) remained significant whereas ENRL lysosomal–LXR did not (immune-adjusted $P = 0.608$; Extended Data Fig. 10c). Similarly, no statistically significant association was detected for ENRL lysosomal–LXR in prespecified post-surgical recurrence (GSE229706, $n = 123$; Extended Data Fig. 10b) or exploratory post-treatment single-cell major pathological response (GSE207422, AUROC = 0.500; Supplementary Fig. 1e); nominal associations appeared in non-ICB TCGA-LUAD (nominal $P = 0.0195$; Extended Data Fig. 10d) and exploratory open pan-cancer ICB overall survival ($n = 115$, urothelial-driven, BH-adjusted $q = 0.0797$, attenuating to $P = 0.163$ after immune-infiltration adjustment; no significant association in melanoma or pooled response $n = 164$; Supplementary Fig. 1c,d), and Visium spatial co-localization was descriptive (1 of 4 invasive sections block-permutation $P_{\text{blk}} = 0.0050$; invasive versus adenocarcinoma in situ Mann–Whitney $U$ $P = 0.133$; Supplementary Fig. 1f). Together, these results caution against over-claiming a survival biomarker while establishing two practical clinical principles: bulk tumour-versus-NAT contrasts invert macrophage-enriched checkpoint readouts, and targeted clinical panels require ≥30% gene-coverage and immune-infiltration controls.

## Discussion

The absence or biological alteration of matched local healthy controls is a recurring structural vulnerability in clinical single-cell and spatial medicine rather than a minor preprocessing nuisance. By treating co-sampled non-target bystander cell types within every clinical biopsy as internal negative controls, ENRL provides a leak-free framework that improves multi-organ disease-effect estimation, narrows valid 95% confidence bounds by 43.7%, reduces pretrained scGPT cohort bias without local controls and flags unexpected infiltrating cell types without retraining.

Applying this framework reconciles and sharpens three prominent biomedical observations across prior human atlas studies. First, multi-disorder brain atlases reported shared glial programs across disorders[1]; our split-control and multi-bank Conflict-EB analyses show external-reference sharing accounts for much of that apparent convergence, while NeuroPro proteomics[45] and Kitagawa decomposition[46] indicate ENRL-recovered microglial changes reflect mainly intrinsic remodelling (median 84.4%) rather than abundance shifts. Second, our cross-organ sc/sn transfer extends prior reports of microglial activation-gene depletion in brain snRNA-seq[10,11], showing one lung-trained classifier flags severe capture distortion in brain and liver without retraining. Third, in surgical lung cancer, paired TCGA-LUAD, 92,330-cell scRNA-seq and Xenium analyses refine bulk NAT field-cancerization studies[13,14] by locating inverted checkpoints (*PDCD1LG2*, *CD274* and *TLR7*) in macrophage- and vessel-enriched compartments, while $\geq 30\%$ coverage and immune-infiltration controls show the exploratory lysosomal–LXR program lacks independent survival value beyond *IFNG* and *CD274*.

Organ-, cohort- and protocol-specific patterns also distinguish demonstrated associations from plausible underlying mechanisms. Because nuclear RNA export, intron retention and cytosolic mRNA localization are conserved across human tissues, transcript biochemistry plausibly explains why lung-derived sc/sn capture predictors generalize to brain and liver, although direct subcellular fractionation will be needed to confirm causality. Conversely, ENRL's reduced correlation in malignant renal cell carcinoma (contrasted with non-malignant KPMP kidney) is consistent with widespread somatic copy-number aneuploidy violating shared

target–bystander scaling, and overlap between HLCA macrophage candidates and COPD/IPF inflammation underscores that non-malignant microenvironmental injury can mimic tumour-field shifts. Likewise, in the single Xenium Prime 5K FFPE lung cancer section, strong $4 \times 4$ spatial-tile correlation between macrophage checkpoints and $CD8^{+}$ niches alongside near-zero 50-µm single-cell contact correlation points to shared mesoscale inflammatory regions rather than demonstrated direct macrophage–T-cell synapses.

Four limitations materially affect interpretation and deployment. First, when full single-cell embedding integration across cohorts is the primary objective, specialized generative models such as MrVI[20] and SysVI[19] outperform retraining-free ENRL-HNBVAE for cell-embedding mixing and retrained unexpected-cell detection (Extended Data Fig. 2a,b). Second, although ENRL suppresses null false positives to 0.00–0.17%, empirical discovery FDR under active disease (24–62%; Supplementary Table S2a) and residual same-bank correlation across brain disorders (Supplementary Table S11f) show that internal-control correction reduces rather than eliminates cross-biobank variance, requiring calibrated 95% confidence bounds and stability scores alongside point estimates. Third, reliable transfer requires $M \geq 3$ bystanders, overlapping expression support (Assumption A2), non-aneuploid target biology and same-protocol capture consistency verified pre-test via metadata and Class I–III tiers (because $q_{\mathrm{r}}$ is a post hoc ground-truth metric). Fourth, all analyses here use secondary open human cohorts without controlled-access clinical trials; definitive separation of cancer-field checkpoint reprogramming from organ-donor agonal and bulk-cellularity effects will require prospective experimental validation—specifically a powered $N = 72$ three-arm study ($n = 24$ paired tumour–NAT, $n = 24$ healthy donor lungs and $n = 24$ chronic inflammatory lung controls combining 13-plex cyclic FFPE immunofluorescence, Xenium Prime 5K, timed warm-ischemia controls and ex vivo macrophage co-culture; Supplementary Information).

## Acknowledgements

We thank the investigators and consortia who generated and publicly shared the human brain, lung, liver, gut, heart, kidney, spatial and clinical immunotherapy atlases analysed in this study.

## Author contributions

K.G. conceived the study, developed the ENRL theoretical framework and software package, performed all computational analyses and benchmarking, interpreted the results and wrote the manuscript.

## Competing interests

The author declares no competing interests.

## Additional information

Supplementary Information (Supplementary Fig. 1, Supplementary Note 1, Supplementary Tables S1a–S11v, Reporting Summary and the prospective spatial proteomics validation protocol) is available for this paper. Correspondence and requests for materials should be addressed to Kai Guo (kaiguo@umich.edu).

# Methods

## Cohorts, quality control and donor pseudobulk profiles

All secondary analyses treated the unique biological donor or patient as the statistical unit and enforced strict anti-leakage splits. Human brain benchmarks comprised 1,228 unique quality-controlled dorsolateral prefrontal cortex donors (Supplementary Table S9d): 1,121 donors across ten within-bank-controlled cohorts (PsychAD MSSM $n = 827$, PsychAD HBCC $n = 214$ and SEA-AD $n = 80$ comprising 59 Alzheimer's and 21 sealed controls)[1,3] forming 45 disorder pairs, 54 external healthy reference donors (Liu et al.)[2] and 53 single-arm PsychAD RADC Alzheimer's donors[1] (requiring ≥15 nuclei per donor-lineage; reconciled healthy counts in Supplementary Table S9e match Supplementary Table S9d). SEA-AD additionally contributed eight cortical and subcortical regions (Supplementary Table S5a), 41,553 immune nuclei and 180-gene middle temporal gyrus MERFISH (1.89 million cells, 27 donors; Supplementary Table S5b). The deduplicated ROSMAP cohort (Mathys et al.[7] after excising all 103 Rush participant identifiers overlapping Liu et al.[2]; Supplementary Table S11e) provided a fifth brain bank. Sealed SEA-AD controls ($n = 21$) were never accessed during training, shift estimation, variable-gene selection or $S_0$ calibration.

Human lung and paired sc/snRNA-seq benchmarks included HLCA[4] (10 lung adenocarcinomas, 26 NAT, 97–132 organ-donor healthy lungs and living biopsies), Renaut et al.[6] (4 paired NSCLC patients strictly restricted to Cell versus Nucleus aliquots in Supplementary Table S10a), LuCaS+[5] (364 NSCLC patients), GSE229706[50] (123 early lung adenocarcinomas) and Thrupp et al.[11] (GSE153807 paired human brain microglia). Four additional organs spanned liver cirrhosis (GSE136103[30] versus Andrews et al.[12] and MacParland et al.[31]), Crohn's gut (GSE134809[32] versus Elmentaite et al.[33]), heart failure (GSE145154[34] versus GSE121893[35] and GSE161470[36], expanded with Reichart et al. 2022[37] 52 dilated cardiomyopathy and 18 normal ground-truth donors (881,081 nuclei) versus Selewa et al. 2023[38] 49,359 nuclei, $n = 3$, zero donor overlap) and kidney (renal cell carcinoma GSE159115[39] versus GSE131685[40], contrasted with non-malignant KPMP v1.5[41] 37 chronic kidney disease, 14 acute kidney injury and 26 normal ground-truth donors (225,177 cells) versus Stewart et al.[42] 40,268 cells, 13 normal donors). High-plex single-cell spatial validation used public 10x Genomics Xenium Prime 5K FFPE Human Lung Cancer (278,328 raw and 267,436 quality-controlled cells with ≥30 transcripts across 5,001 genes, 4,908 intersecting HLCA and Renaut et al.; Supplementary Tables S11s–v).

Clinical oncology immunotherapy cohorts ($n = 411$ across eight GEO studies and nine splits) comprised GSE161537[51] ($n = 82$), GSE190265 and GSE190266[52] ($n = 43$ and $n = 70$), GSE135222[53] ($n = 27$), GSE136961[54] ($n = 21$), GSE126044[55] ($n = 16$), GSE343205[56] (training $n = 68$ and validation $n = 60$) and GSE207422[48] ($n = 24$ bulk and 92,330 single cells), paired with non-ICB surgical controls TCGA-LUAD[47] (515 primary tumours, 58 tumour–NAT pairs) and TCGA-LUSC[57] (501 primary tumours; $n = 996$ overall survival and $n = 997$ progression-free survival complete records). Open full-transcriptome pan-cancer ICB cohorts comprised GSE176307[58] (urothelial, $n = 88$ overall survival and 87 response), GSE78220[59] (melanoma, $n = 27$ overall survival and 28 response) and GSE91061[60] (pre-treatment melanoma, $n = 49$ response-evaluable), alongside six human lung adenocarcinoma 10x Visium sections (GSE189487[49], 17,558 spots). Orthogonal brain proteomics used NeuroPro[45] (38 mass-spectrometry studies, 5,311 proteins) evaluated on donor-level $\log_2(\mathrm{CPM} + 1)$ full-genome (12,706 microglial and 12,908 astrocytic expressed protein-coding genes) and strictly pure-MSSM-control top-2,000 autosomal protein-coding variable genes.

## Bystander shift correction, comparators and triangulation

Donor-level pseudobulk $\log_2(\mathrm{CPM} + 1)$ contrasts and Welch–Satterthwaite standard errors were computed using the aridi-enrl v1.0.0 package (aridi_enrl.proximal). Reference-only gene covariates concatenated per-lineage reference mean, cross-lineage mean and standard deviation, lineage specificity z-score, donor dispersion, detection rate and rank-k SVD embeddings of centred lineage profiles. To guarantee zero LOLO fold leakage (unit-tested for bit-identity under held-out perturbation), the two 1-Lipschitz permutation-invariant bystander summaries (mean and median bystander contrast) were recomputed strictly inside each LOLO fold excluding the held-out lineage (emitting a runtime warning and dropping shift summaries when $M = 2$), while target prediction used all $M$ bystanders. Standard-error calibration clipped the fold-local scale factor to [0.8, 3.0] identically across all debiased methods.

Six comparators were ran symmetrically: (1) Naive external referencing; (2) Bystander-Mean DiD; (3) Bystander-SVD (rank $\min(2, M - 1)$ truncated SVD weighted by inverse $\ell_1$ reference distance); (4) Bystander-EB shrinkage (James–Stein scalar shrinkage); (5) closed-form ENRL-RidgeLOLO (regularization $\alpha = 10.0$); and (6) ENRL-CrossGeneNet (frozen Ridge skip connection, spectral-normalized hidden layers, zero-initialized mean head and calibrated heteroscedastic ensemble variance; benchmarked at hidden dimension 64, 2 ensemble members and 25 epochs across multi-organ tasks, and 3 members / 35 epochs in Supplementary Table S8b; package defaults 128, 5 and 80). DiD, SVD and EB used cross-bystander sample dispersion (0.15 floor) before identical variance standardization and symmetric gene-grouped conformal calibration. Conflict-EB combined two external references via DerSimonian–Laird conflict variance, Gaussian gating ($z_0 = 2.0$) and empirical-Bayes shrinkage, outputting posterior $z$-scores and Theorem 1 breakdown values. When $m \geq 1$ local controls were present (Supplementary Table S4c), minimal-bridge fusion applied reference-stabilized variance and DerSimonian–Laird conflict inflation for precision-weighted fusion.

## Uncertainty bounds, leakage sensitivity and sc/sn gating

Out-of-fold density-ratio weights were estimated via two-fold gene-grouped L2 logistic regression (regularization $C = 0.5$, weight clipping [0.1, 20.0]) on reference-only covariates with fold-local class priors, and passed identically into weighted split conformal intervals[43,44] (returning infinite width whenever finite-sample coverage cannot be certified) across all debiased estimators. Proposition 1 evaluated the heteroscedastic plug-in lower bound under $L_1\varepsilon < 1$ separately for Ridge ($L_1^{\text{Ridge}} = 0.8573$, $\beta_{\text{LOLO}} = 0.5057$) and batched full-panel neural Jacobians across 16,544 genes ($L_1^{\text{MLP}} = 1.8824$, $\beta_{\text{LOLO}} = 0.5267$) on both fixed and refitted models (Supplementary Table S8b). For cross-organ sc/snRNA-seq transfer, the unified pre-test classifier (classify_scsn_identifiability) was applied identically to Supplementary Tables S5e and S5f using pre-test HLCA macrophage detection rates (with paired Renaut et al. lung detection fallback explicitly flagged for genes absent from the 28,000-gene HLCA panel) and lung-calibrated technical variance.

## Single-cell modelling, foundation models and spatial tests

ENRL-HNBVAE (128 gene modules, 16-dimensional biological and 8-dimensional technical latents) was trained offline on 30,609 MSSM microglia (2,035 genes). Three-stage streaming MAP inference (chunk size 10,000 cells, contiguous donor remapping) computed Pass 0 frozen latents for the hybrid Pre-MAP open-set gate $S_0$ (standardized on 70/30 offline controls), Pass 1 global cohort shift and Pass 2 chunk-level biological latents. Isolated subprocess scaling (Supplementary Table S7d) measured 10,000–500,000 cells at strictly matched 0.08 sparse-CSR density for both (20, 5) and default (35, 10) optimization steps.

Dual foundation-model benchmarks fine-tuned Geneformer-V2-104M (295,681 LoRA parameters, rank 8, $\alpha = 16$) and scGPT-Human (197,121 LoRA parameters, rank 8) on 15,000 donor-disjoint MSSM microglia and evaluated all models, including matched-prevalence Pre-MAP $S_0$, on the identical 18,754-cell SEA-AD query subset (Supplementary Tables S11a–d). Single-arm Regime B Harmony used only MSSM plus SEA-AD Alzheimer's cells, projecting sealed controls via 15-nearest-neighbour barycentric displacement. For input-level scGPT debiasing, raw counts were rescaled by $2^{-\delta}$ and renormalized to each cell's post-shift total counts. Multi-cohort survival analyses used cohort-stratified Cox models with strict ≥30% gene-coverage gating, symmetric PD-L1 and immune-infiltration covariates, explicit separation of primary 11-program and post-hoc decomposition FDR families (Supplementary Table S6f) and 7-program Benjamini–Hochberg FDR across open pan-cancer ICB cohorts (Supplementary Tables S11j,k). Visium spatial co-localization (Supplementary Table S11o) used exact histological stage metadata and 1,000 two-dimensional 4 × 4 tile block permutations. Xenium Prime 5K lung cancer cells (Supplementary Tables S11s–v) were assigned to six lineages via canonical marker scores, cross-modality bystander shifts (Xenium versus HLCA healthy) were evaluated across 4,908 shared genes against paired Renaut et al. ground truth via ProximalShiftEstimator, and $CD8^{+}$ niche enrichment contrasted 50-μm single-cell contact counts against 1,000 two-dimensional 4 × 4 tile block permutations (17,172 macrophages × 11,211 $CD8^{+}$ cells).

## Data availability

All analysed datasets are publicly available or previously published human cohorts requiring zero controlled-access clinical trial portals: PsychAD[1] via CZ CELLxGENE (https://cellxgene.cziscience.com/collections/84ce6837-548d-4a1f-919f-0bc0d9a3952f); ROSMAP (Mathys et al.[7], deduplicated against Liu et al.[2] to 324 disjoint donors); SEA-AD via Allen Brain Atlas and AWS Open Data; HLCA[4], healthy colon[33], Reichart et al. heart[37], Selewa et al. heart[38], KPMP v1.5 kidney[41] and Stewart et al. kidney[42] via CZ CELLxGENE; 10x Genomics Xenium Prime 5K FFPE Human Lung Cancer (v3.0.0) via 10x Genomics public datasets; Renaut et al.[6], LuCaS+[5], Thrupp et al. (GSE153807)[11], Andrews et al. (GSE185477)[12], MacParland et al. (GSE115469)[31], GSE136103[30], GSE134809[32], GSE145154[34], GSE121893[35], GSE161470[36], GSE131685[40], GSE159115[39], GSE229706[50], GSE161537[51], GSE190265 and GSE190266[52], GSE135222[53], GSE136961[54], GSE126044[55], GSE343205[56], GSE207422[48], GSE176307[58], GSE78220[59], GSE91061[60] and GSE189487[49] via NCBI GEO or Zenodo; TCGA-LUAD[47] and TCGA-LUSC[57] via UCSC Xena and GDC; NeuroPro[45] via Nature Communications Supplementary Data 1; and pretrained Geneformer-V2-104M and scGPT-Human weights via HuggingFace. All Supplementary Tables (Supplementary Tables S1a–S11v) and manifest metadata are provided in the Supplementary Information.

## Code availability

The open-source Python reference package aridi-enrl v1.0.0 are available on GitHub at https://github.com/guokai8/aridi-enrl.

## Methods references

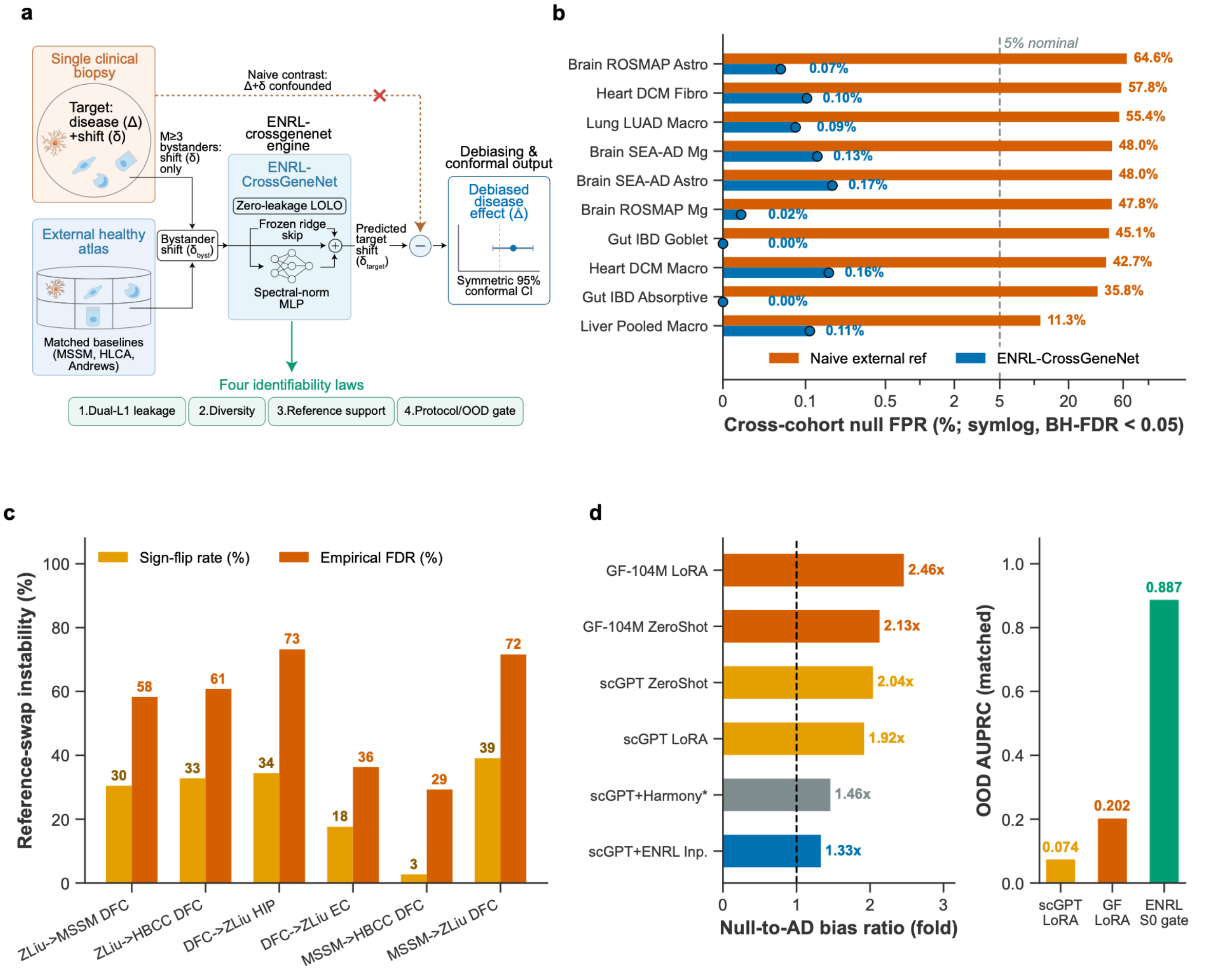

**Fig. 1 | The missing-control crisis across human organs and foundation models and the ENRL principle.** **a**, Schematic of within-biopsy internal negative-control correction (ENRL), leak-free leave-one-cell-type-out (LOLO) shift estimation (ENRL-CrossGeneNet: frozen Ridge skip plus spectral-normalized MLP), calibrated 95% confidence bounds and four operating rules. **b**, Cross-cohort biological-null false-positive rate (BH-FDR < 0.05; symmetric logarithmic scale; dashed line, 5% nominal) for naive external referencing (orange) versus ENRL-CrossGeneNet (blue) across 10 representative five-organ well-matched comparisons ($M \geq 3$, Assumption A2 valid, non-malignant: 11.3–64.6% to 0.00–0.17%; Supplementary Tables S10a, S11e and S11g–i; Fig. 2a benchmarks the 9 core four-organ tasks). **c**, Microglial direction-reversal rate (sign flips, gold, up to 39.1%) and empirical FDR (orange, up to 73.2%) across six external brain-bank or cortical-region reference swaps (Supplementary Table S1b). **d**, Dual 100M+-cell foundation-model benchmark (Geneformer-V2-104M (GF-104M) embedding probe and scGPT-Human pretrained or LoRA; 18,754 SEA-AD immune cells): cohort-to-Alzheimer's bias ratios (left; dashed line, 1.0; asterisk denotes leak-free single-arm Harmony fitted on reference plus query disease cells only; ENRL Inp. denotes count-level debiasing) and retraining-free unexpected-cell detection ($S_0$ OOD AUPRC = 0.887 versus LoRA 0.074–0.202; right; full LoRA head and latent-calibration comparisons in Extended Data Fig. 2d and Supplementary Tables S11a–d).

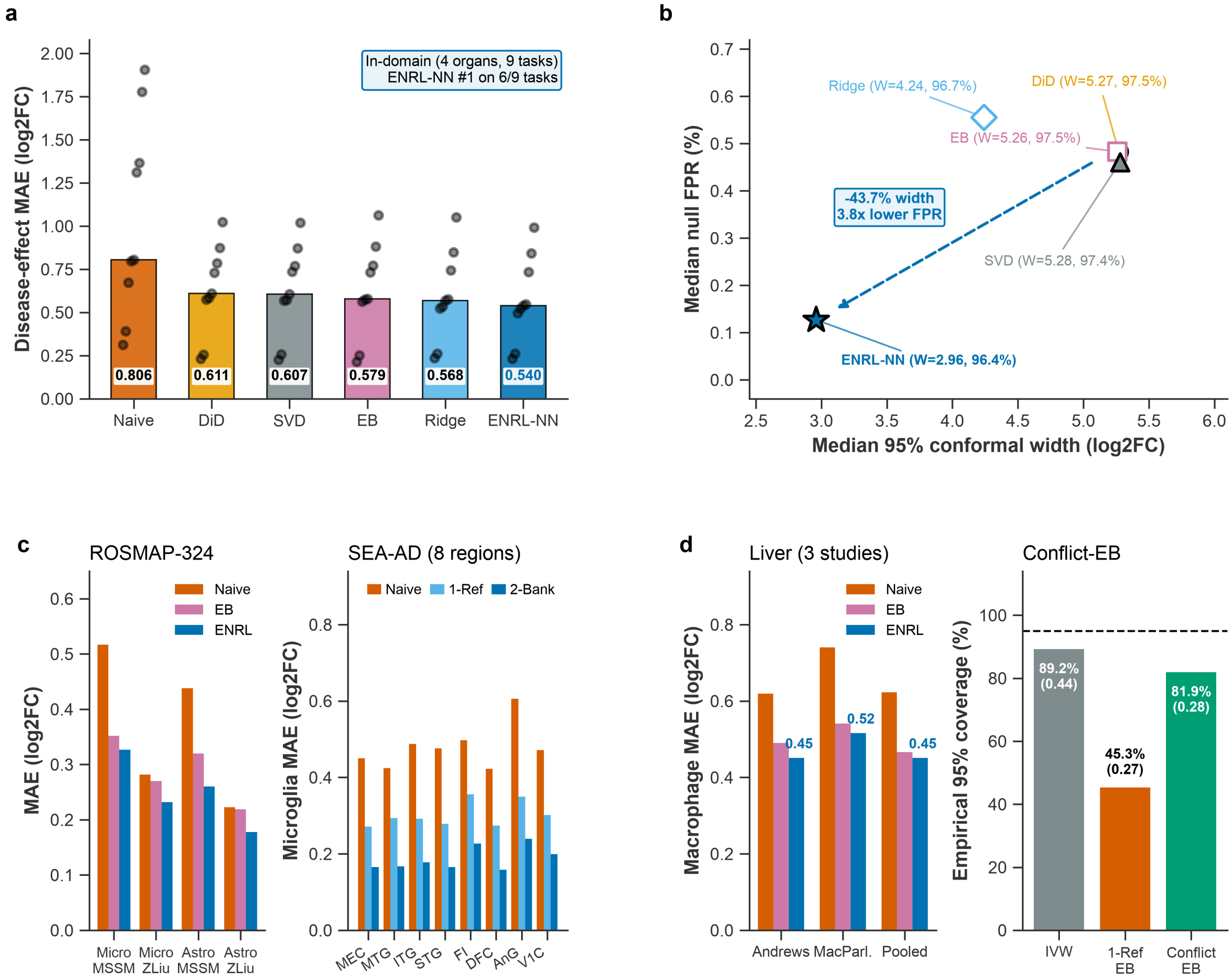

**Fig. 2 | Multi-organ accuracy, calibrated 95% confidence bounds, 324 independent ROSMAP donors and liver triangulation.** **a**, Median disease-effect MAE (bars) and individual task values (grey circles) across all nine core well-matched tasks spanning four organs (brain, lung, liver and gut: Naive 0.806, Bystander-DiD 0.611, Bystander-SVD 0.607, Bystander-EB 0.579, ENRL-Ridge 0.568 and ENRL-CrossGeneNet 0.540 $\log_2$FC; first on six of nine tasks; pooled 14-task five-organ median 0.544; Supplementary Table S10a). **b**, Median null false-positive rate versus median 95% conformal width ($W$; empirical coverage in parentheses) across the nine core tasks showing 3.8-fold lower median null false positives (0.127% versus 0.483%) and 43.7% narrower valid bounds (2.96 versus 5.26 $\log_2$FC at 96.4% empirical coverage; Supplementary Table S10a). **c**, External brain generalization across 324 independent ROSMAP donors (four of four ENRL wins versus MSSM and Liu et al. ('ZLiu'); left; conformal widths in Extended Data Fig. 6e and Supplementary Table S11e) and eight SEA-AD regions (two-bank ENRL MAE −54% to −65%; right; Supplementary Table S5a). **d**, Three-study liver macrophage MAE (GSE136103 versus Andrews et al., linearized MacParland et al. and pooled $n = 9$; left) and empirical 95% coverage (parentheses show MAE in $\log_2$FC; dashed line, 95% nominal) showing rescue by two-study Conflict-EB (81.9%, MAE 0.28) over single-reference EB (45.3%, MAE 0.27) and unshrunk inverse-variance weighting (IVW, 89.2%, MAE 0.44; right; Supplementary Table S11h).

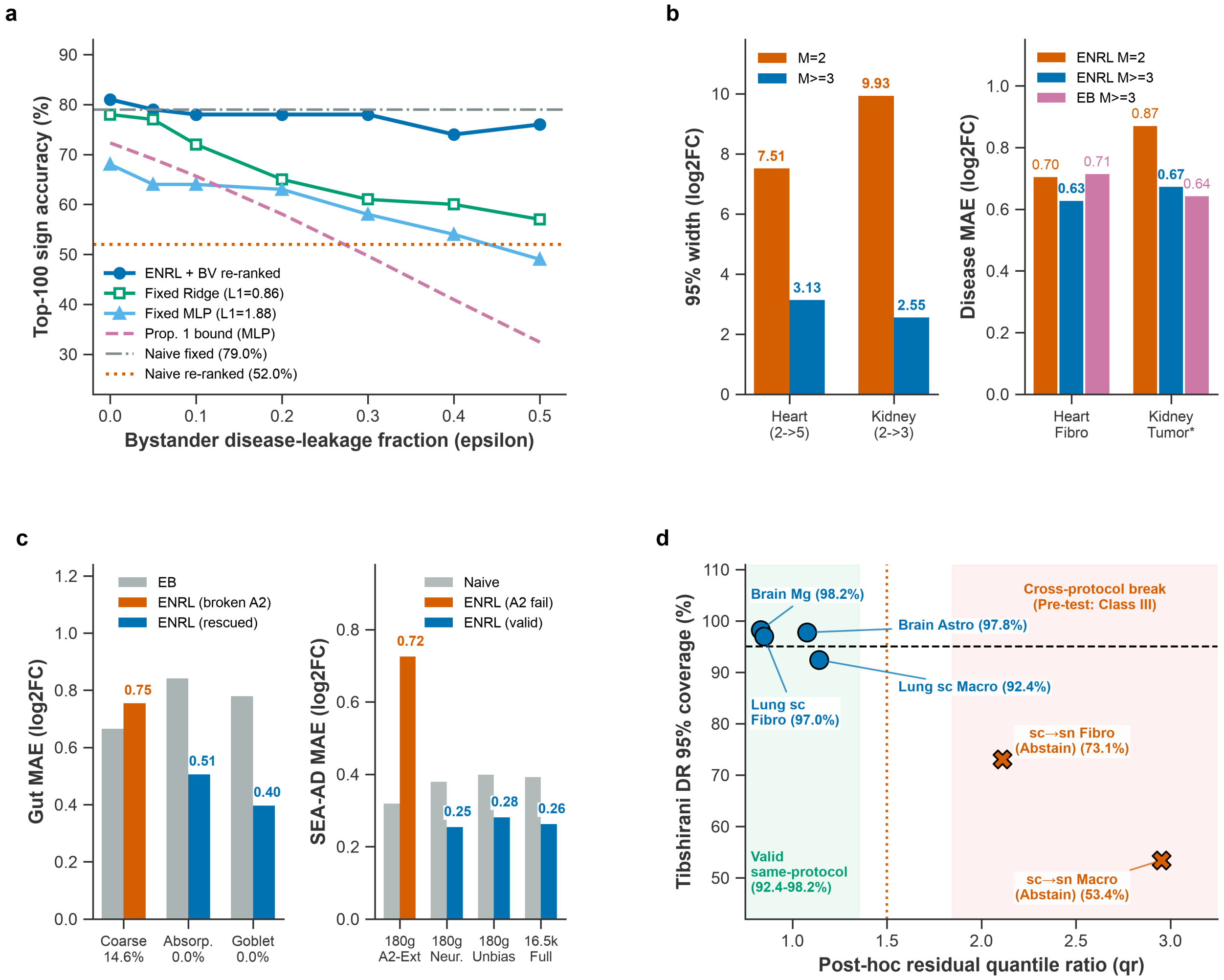

**Fig. 3 | Four operating rules verified by violating and restoring requirements in human tissues.** **a**, Law 1 (bystander disease-spillover sensitivity across 16,544 brain genes; local dual-$\ell_1$ constants $L_1^{\text{Ridge}} = 0.86$, $L_1^{\text{MLP}} = 1.88$): top-100 direction accuracy across spillover fraction $\varepsilon$ for breakdown-value (BV) re-ranked ENRL (blue circles), fixed Ridge (green squares), fixed MLP (sky-blue triangles), Proposition 1 MLP lower bound (pink dashed), fixed top-100 Naive (grey dash-dot, 79.0%) and re-ranked Naive (orange dotted, 52.0%; Supplementary Table S8b). **b**, Law 2 ($M \geq 3$ bystander-diversity rescue): expanding $M = 2$ (orange) to $M = 5$ (heart fibroblasts) and $M = 3$ (kidney proximal tumour; asterisk denotes somatic aneuploidy boundary) narrows 95% confidence bounds (left: 7.51 to 3.13 and 9.93 to 2.55 $\log_2$FC) and lowers MAE (right: 0.70 to 0.63 and 0.87 to 0.67 versus EB; Supplementary Tables S11g and S11n). **c**, Law 3 (overlapping expression support, Assumption A2): coarse gut epithelium (x-axis percentages show ENRL null FPR: 14.6%, MAE 0.75) versus subtype-resolved absorptive and goblet epithelia (0.0%, MAE 0.51 and 0.40; left; Supplementary Tables S10a and S11i), and SEA-AD 180-gene subsampling (right) comparing A2-extreme target-specific ('A2-Ext', gap 6.19, MAE 0.72), moderately neuronal-biased ('Neur.', gap 0.85, 0.25), unbiased ('Unbias', 0.28) and full 16,544-gene genome ('16.5k Full', 0.26; Supplementary Table S11p). **d**, Law 4 (post hoc ground-truth residual-error check across six cohorts; full comparator breakdown in Extended Data Fig. 8a,b): residual quantile ratio $q_r$ separates same-protocol regimes (green shading, $q_r \leq 1.15$, 92.4–98.2% coverage; dashed line, 95%; dotted

line, $q_r = 1.5$) from cross-protocol scRNA-seq-to-snRNA-seq failure (pink shading, $q_r$ = 2.11–2.95, 53.4–73.1%; Supplementary Table S8a).

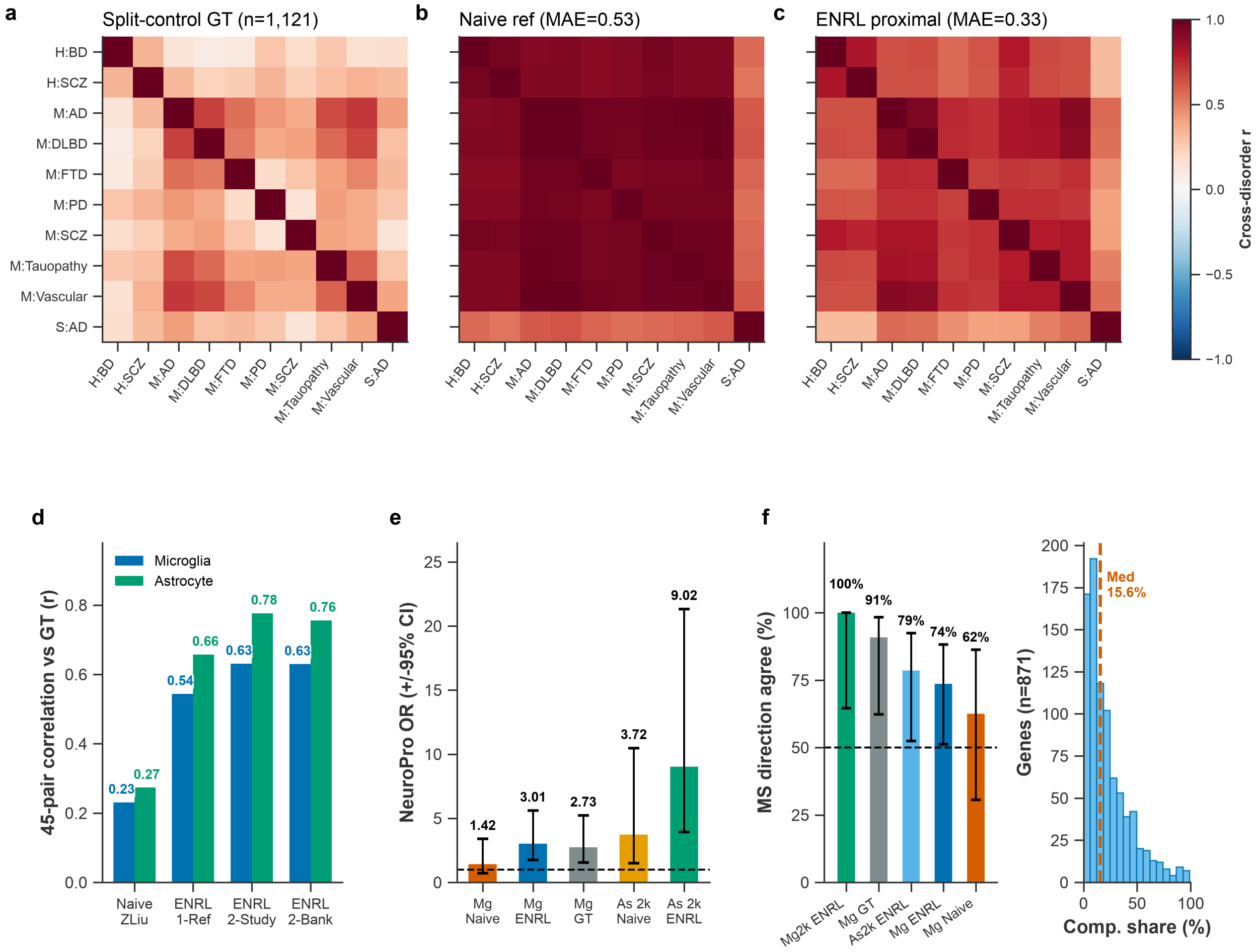

**Fig. 4 | False cross-disorder microglial convergence across 1,228 donors and proteomic validation.** **a–c**, Zero-centred ten-cohort microglial cross-disorder Pearson correlation matrices (RdBu scale, −1 to +1) across eight brain disorders (1,121 within-bank-controlled donors, 45 disorder pairs; prefixes 'H:' HBCC, 'M:' MSSM, 'S:' SEA-AD; astrocyte matrices in Extended Data Fig. 9a–c): split-control ground truth (**a**), naive external Liu et al. ('ZLiu') referencing (**b**, MAE 0.53) and ENRL (**c**, MAE 0.33; Supplementary Tables S9a,b). **d**, 45-pair correlation with ground truth ($r$) across single- and multi-reference Conflict-EB in microglia (blue, 0.23 to 0.63) and astrocytes (teal, 0.27 to 0.78; Supplementary Table S11f). **e**, Donor-level NeuroPro proteomic validation (score $\geq 10$ enrichment odds ratio with asymmetric 95% confidence intervals; dashed line, OR = 1; abundance-matched permutation $P_{\text{ab}}$) on prespecified full-genome expressed protein-coding microglia (12,706 genes: Naive 1.42, $P = 0.258$; ENRL 3.01, $P_{\text{ab}} = 0.001$; SEA-AD ground truth 2.73) and sensitivity top-2,000 pure-MSSM-control variable-gene astrocytes ('As 2k': Naive 3.72; ENRL 9.02, $P_{\text{ab}} = 0.001$; all arms in Supplementary Tables S9c,c2). **f**, Mass-spectrometry direction agreement (asymmetric Wilson 95% confidence intervals; dashed line, 50%; 'Mg2k' ENRL $n = 7$, 'Mg' GT $n = 11$, 'As2k' ENRL $n = 14$, 'Mg' ENRL $n = 19$, 'Mg' Naive $n = 8$ matched proteins; left) and exact Kitagawa decomposition histogram across 871 autosomal protein-coding genes showing compositional abundance share (dashed line, median 15.6% composition versus 84.4% intrinsic remodelling; right; Supplementary Table S3c).

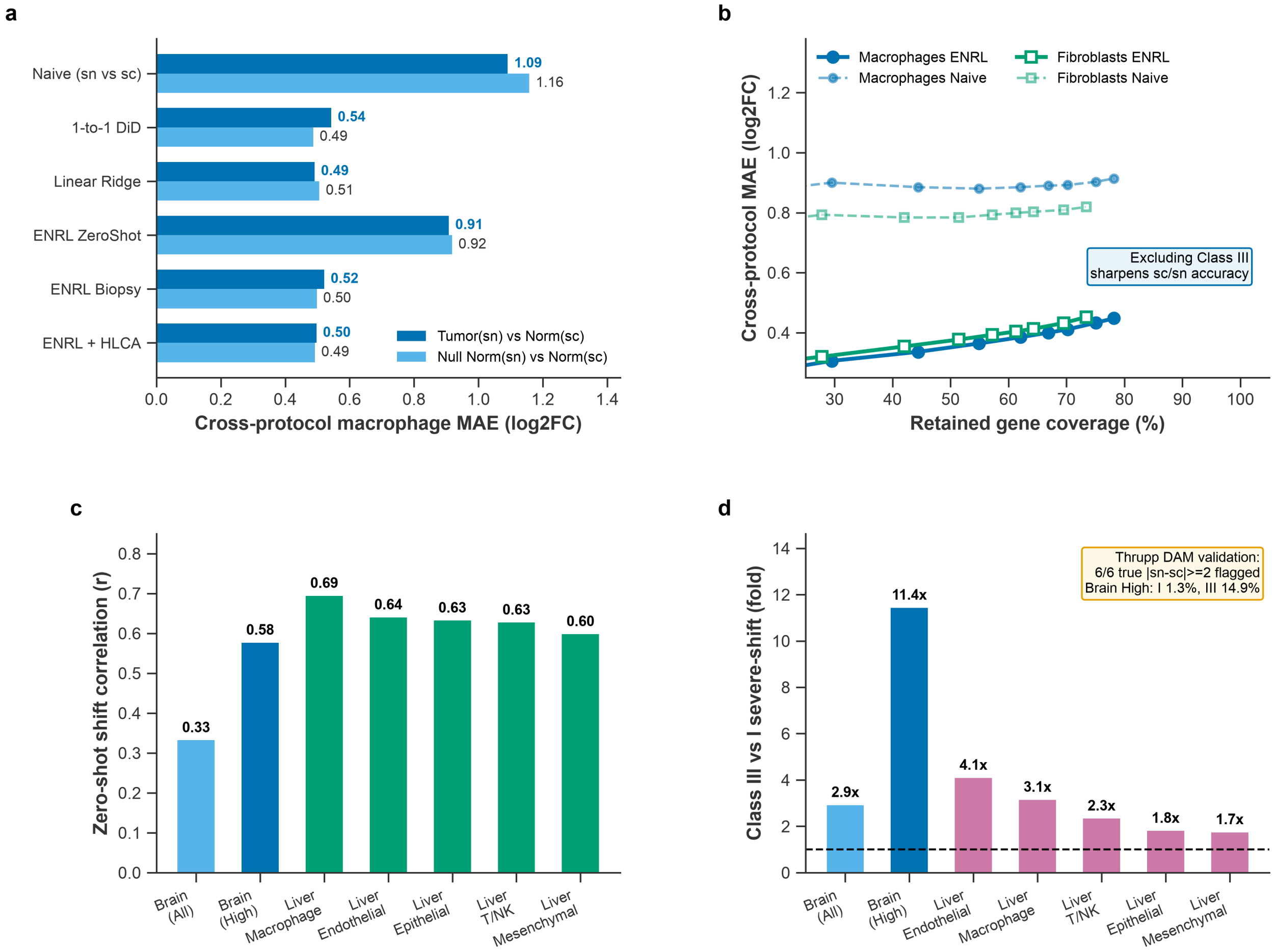

**Fig. 5 | A conserved cross-organ single-cell versus single-nucleus capture-distortion law.** **a**, Patient-matched Renaut et al. lung sc/snRNA-seq bridge ($n = 4$ NSCLC patients, 24 libraries) showing cross-protocol macrophage MAE ($\log_2$FC) for tumour snRNA-seq versus normal scRNA-seq (dark blue: 1.09 to 0.50) and paired-null normal snRNA-seq versus normal scRNA-seq (sky-blue: 1.16 to 0.49; paired-null FPR 63.8% to 0.00%; Supplementary Table S5c). **b**, Pre-test Class I–III coverage-versus-MAE trade-off comparing ENRL (solid lines) against Naive (dashed lines) in macrophages (blue circles) and fibroblasts (green squares; Supplementary Table S5d). **c**, Cross-organ Pearson correlation ($r$) of a lung-only sn-minus-sc shift predictor applied without retraining to paired human brain microglia (Thrupp et al.: all genes 0.33, sky-blue; high-expressed genes 'Brain (High)' 0.58, dark blue) and five paired human liver lineages (Andrews et al., teal, 0.60–0.69; Supplementary Tables S5e and S10b). **d**, Pre-test Class III versus Class I severe-distortion ($|\text{sn} - \text{sc}| \geq 2$ $\log_2$FC) fold enrichment without retraining (dashed line, 1.0-fold): 11.4-fold in high-expressed brain microglia (Class I 1.3%, Class III 14.9%; flagging 6 of 6 severely depleted disease-associated microglial activation genes and 14 of 29 evaluated) and 1.7–4.1-fold across five liver lineages (pink; Supplementary Tables S5e,f and S10b).

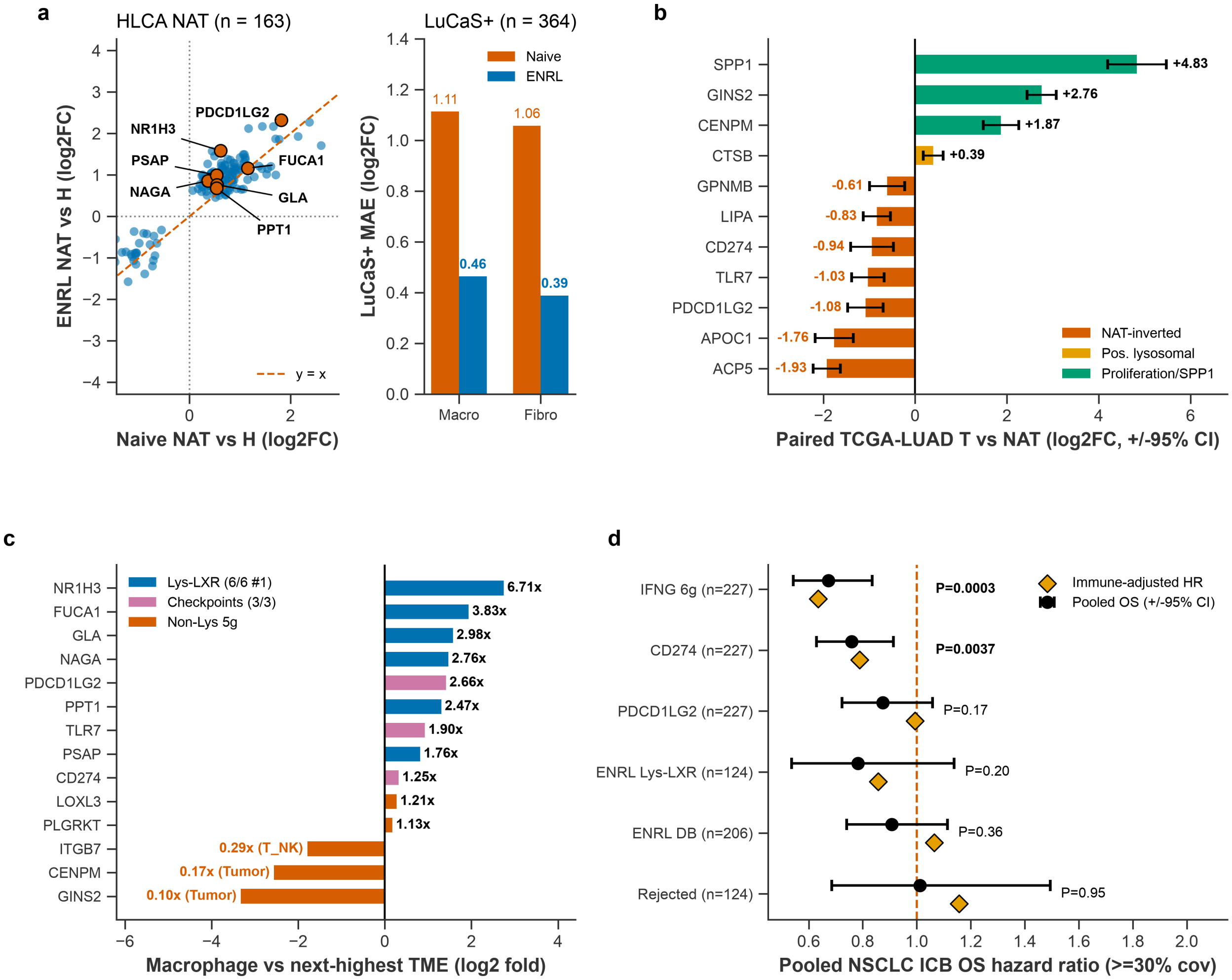

**Fig. 6 | Oncology NAT immune-checkpoint inversion, 92,330-cell TME resolution and clinical panel-coverage controls.** **a**, Exploratory HLCA macrophage NAT-masked candidates ($n = 163$ sky-blue dots; orange circles highlight *PDCD1LG2* and six lysosomal–LXR genes; dashed diagonal, $y = x$; 0 of 163 BH-FDR $< 0.05$; left; Supplementary Table S6a) and LuCaS+ ($n = 364$ NSCLC patients) Class I/II cross-cohort MAE for Naive (orange) versus ENRL (blue) in macrophages (1.11 to 0.46) and fibroblasts (1.06 to 0.39; right; Supplementary Table S6c). **b**, Paired TCGA-LUAD ($n = 58$ tumour–NAT pairs) mean bulk $\log_2$FC with paired 95% confidence intervals ($\pm 1.96 \times$ s.e.m.) coloured by biological group: proliferation/*SPP1* (teal), positive lysosomal *CTSB* (+0.39, gold) and NAT-inverted checkpoints/macrophage mediators (*PDCD1LG2* −1.08, *TLR7* −1.03, *CD274* −0.94, *ACP5* −1.93, *APOC1* −1.76, *LIPA* −0.83, *GPNMB* −0.61; orange; Supplementary Table S6i). **c**, Single-cell localization across 92,330 anti-PD-1 NSCLC cells (GSE207422) plotted as $\log_2$ fold enrichment of macrophages over the next-highest TME lineage (bar lengths; text prints linear fold ratios and top non-macrophage lineage) across lysosomal–LXR (blue, 6/6 first-rank), inverted checkpoints (pink, 3/3) and non-lysosomal genes (orange; Supplementary Table S11l). **d**, Cohort-stratified Cox overall-survival hazard ratios (dashed line, HR = 1.0) in pooled NSCLC ICB cohorts meeting $\geq 30\%$ gene coverage ('>=30% cov'), showing unadjusted HRs with 95% CIs and nominal $P$ values (black circles; prespecified 11-program family plus post hoc 'ENRL DB' and 'Rejected' controls) alongside immune-adjusted HR point estimates (gold diamonds; Supplementary Table S6f).

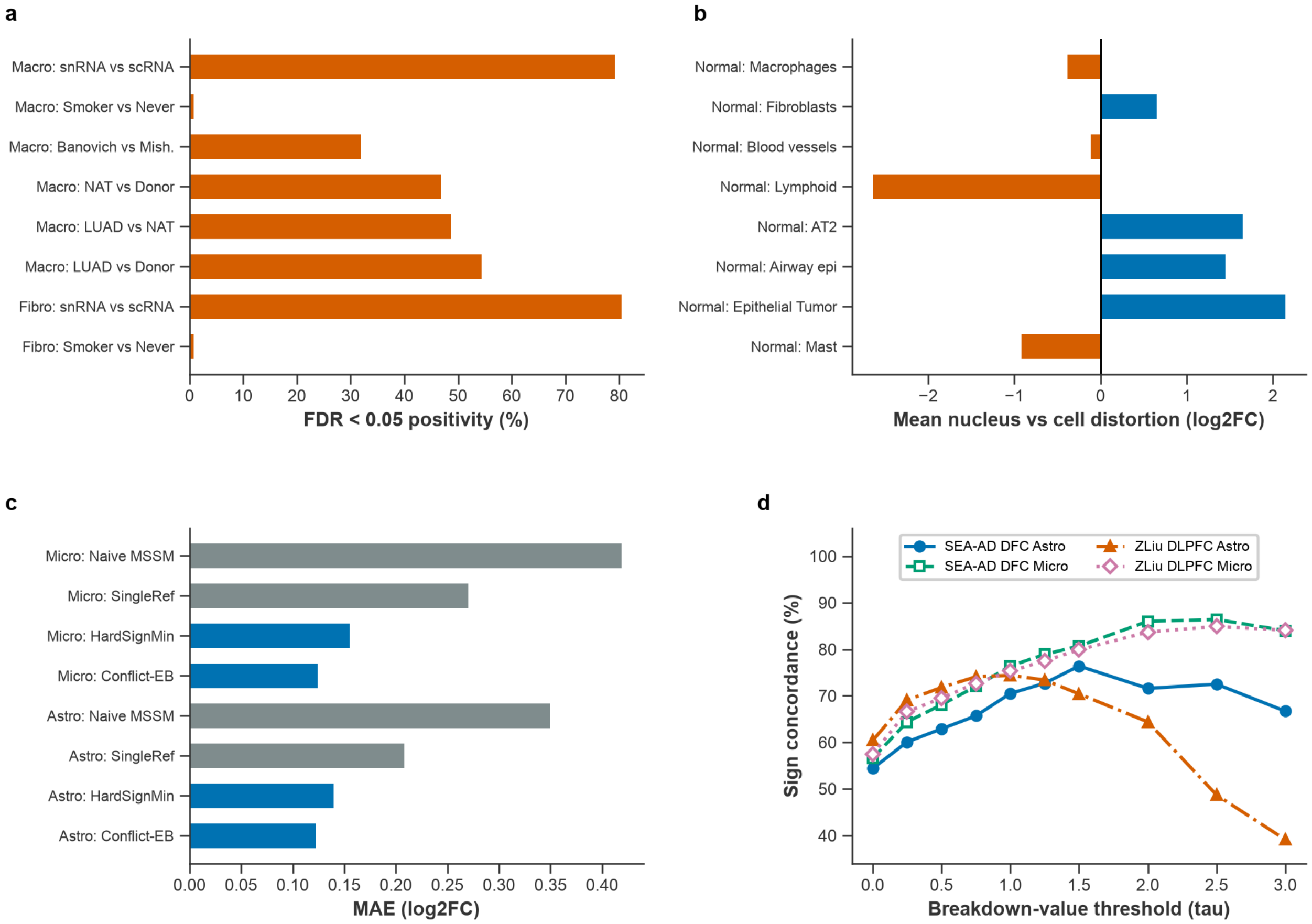

**Extended Data Fig. 1 | Lung harvest distortion, Conflict-EB triangulation and breakdown-value frontier.** **a**, Percentage of genes with BH-FDR $< 0.05$ across eight HLCA technical, smoking, biobank, NAT and LUAD comparisons in macrophages and fibroblasts (Supplementary Table S1c). **b**, Mean paired nucleus-versus-cell abundance distortion ($\log_2$FC; blue positive, orange negative) across eight Renaut et al. normal-lung cell types ('Normal: Epithelial Tumor' reflects the joint epithelial cluster label in Renaut et al.; Supplementary Table S1d). **c**, Disease-effect MAE ($\log_2$FC) in SEA-AD microglia and astrocytes comparing single-reference/naive baselines (grey) against two-reference triangulation ('HardSignMin' and 'Conflict-EB', blue; Supplementary Table S2c). **d**, Top-100 direction concordance across breakdown-value thresholds ($\tau = 0$–$3$) in SEA-AD DFC and Liu et al. ('ZLiu') DLPFC microglia and astrocytes, illustrating high-$\tau$ tail inversion in Liu et al. astrocytes (Supplementary Table S4b).

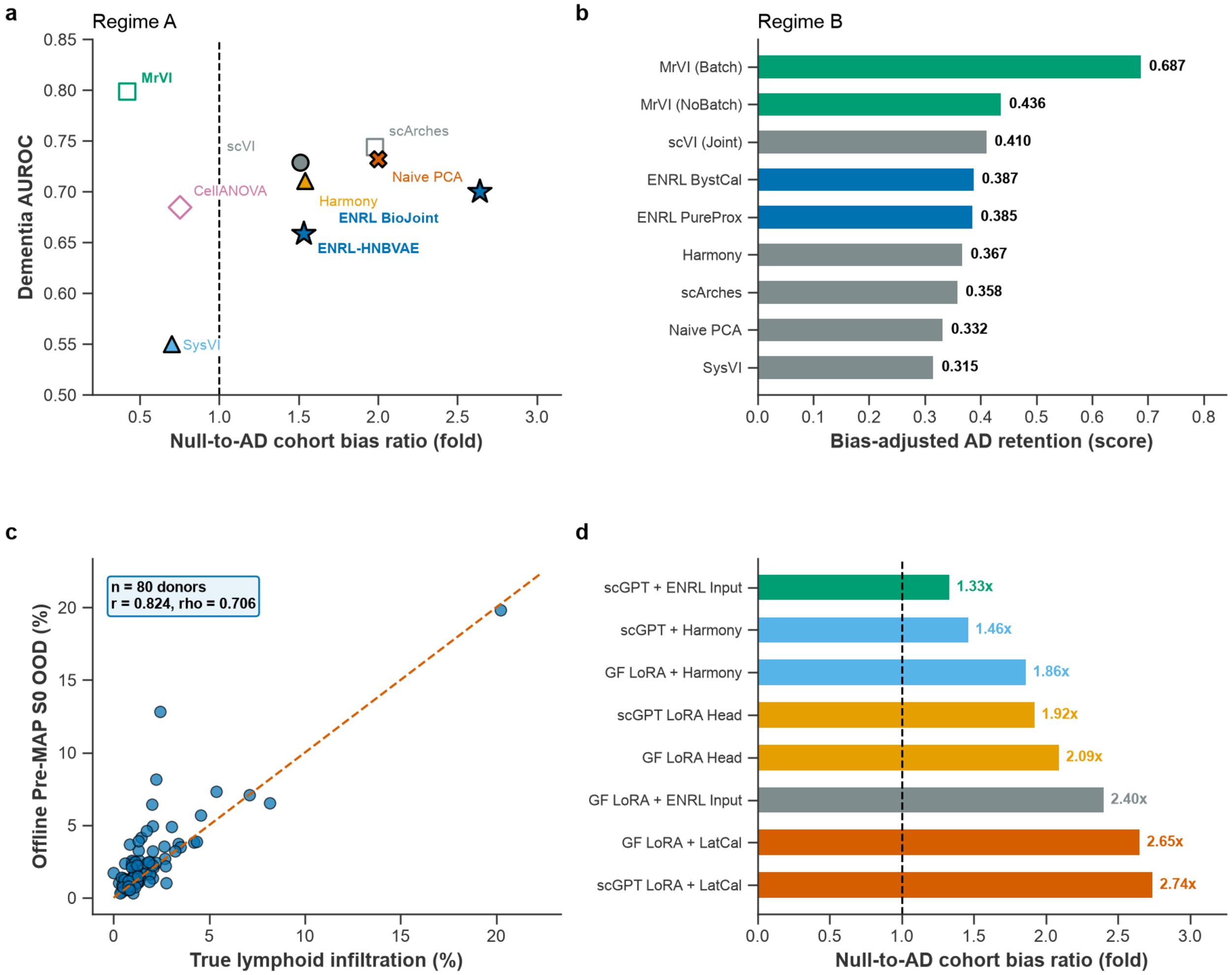

**Extended Data Fig. 2 | Single-cell embedding benchmarks, retraining-free $S_0$ calibration and foundation-model LoRA evaluation.** **a**, Regime A single-cell embedding benchmark (SEA-AD versus MSSM microglia) plotting clinical dementia AUROC against null-to-AD cohort bias ratio (dashed line, 1.0) across nine integrators (Supplementary Table S3a). **b**, Control-free Regime B bias-adjusted Alzheimer's retention across nine integrators (teal, MrVI variants; blue, ENRL variants; grey, other baselines; Supplementary Tables S3d,e). **c**, Retraining-free Pre-MAP $S_0$ unexpected-cell fraction versus true non-microglial lymphoid infiltration across $n = 80$ SEA-AD donors ($r = 0.824$, $\rho = 0.706$; dashed orange line, $y = x$; Supplementary Table S3b). **d**, Complete dual foundation-model LoRA benchmark (18,754 SEA-AD immune cells; complementing Fig. 1d) showing cohort-to-AD bias ratios (dashed line, 1.0; teal, scGPT + ENRL input; sky-blue, Harmony-adjusted; gold, LoRA classification heads; grey, GF LoRA + ENRL input; orange, negative latent-calibration 'LatCal' arms; Supplementary Tables S3e and S11a–d).

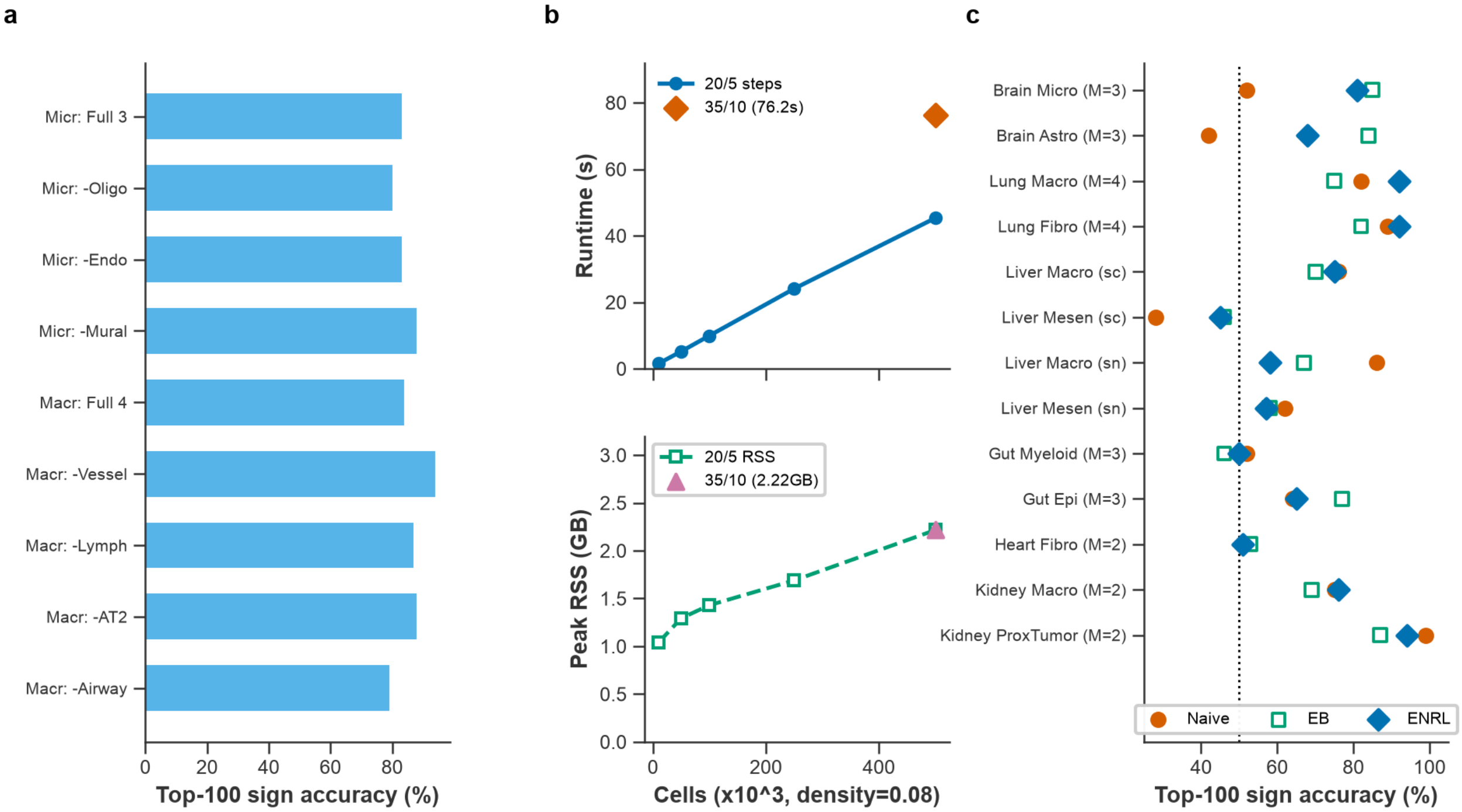

**Extended Data Fig. 3 | Leave-one-bystander-out robustness, 500,000-cell scaling and full 13-task benchmark.** **a**, Leave-one-bystander-out sensitivity tests showing top-100 direction accuracy (%) in brain microglia (full 3 bystanders minus each lineage) and lung macrophages (full 4 bystanders minus each lineage; Supplementary Table S7c). **b**, Isolated fresh-subprocess scaling from 10,000 to 500,000 cells at matched 0.08 sparse-CSR density showing wall-clock runtime (top: 20/5 optimization steps blue line, 45.3 s at 500k; 35/10 default steps orange diamond, 76.2 s) and peak RSS memory (bottom: 20/5 green squares; 35/10 pink triangle, 2.22 GB; Supplementary Table S7d). **c**, Unstratified 13-task six-organ top-100 direction accuracy (dotted line, 50% chance) comparing Naive (orange circles), Bystander-EB (green squares) and ENRL-CrossGeneNet (blue diamonds; Supplementary Table S10a).

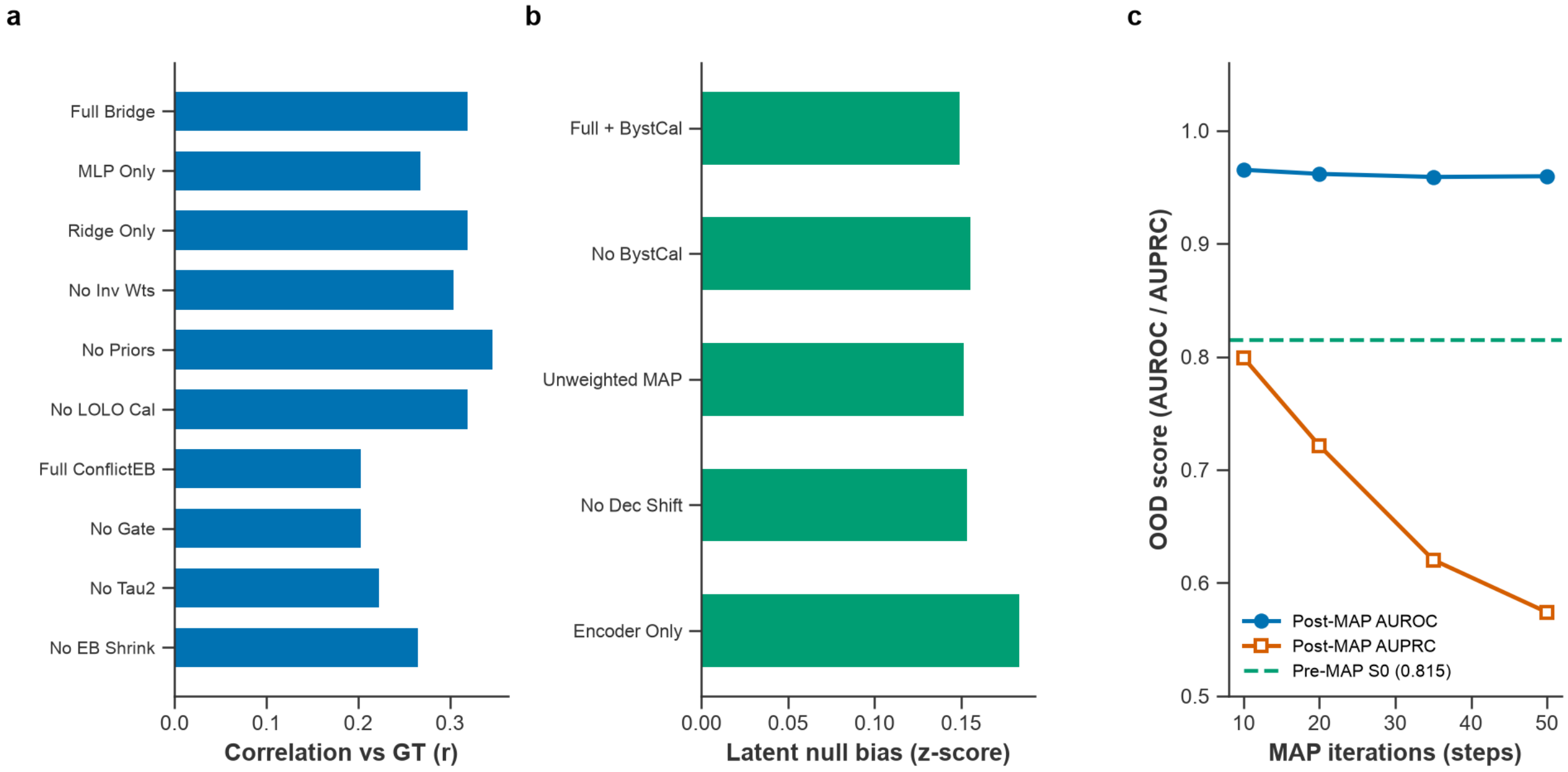

**Extended Data Fig. 4 | Component ablations and Pre-MAP versus Post-MAP $S_0$ unexpected-cell stability.** **a**, Microglial component ablations plotting genome-wide correlation with ground truth ($r$) across single-reference 'ProximalNet' ablations (top six rows) and multi-reference 'Conflict-EB' ablations (bottom four rows; empirical-Bayes shrinkage lowers genome-wide $r$ while reducing MAE from 0.200 to 0.121 $\log_2$FC and null FPR from 0.12% to 0.00%; Supplementary Table S7a1). **b**, ENRL-HNBVAE component ablations showing latent null cohort bias ($z$-score) across five model variants (Supplementary Table S7a2; hyperparameter sweeps in Supplementary Tables S7b1,b2). **c**, Post-MAP unexpected-cell detection AUROC (blue circles) and AUPRC (orange open squares) across 10–50 MAP optimization iterations compared with constant retraining-free Pre-MAP $S_0$ AUPRC (dashed teal line, 0.815 across 41,553 SEA-AD immune cells; Supplementary Table S7b2).

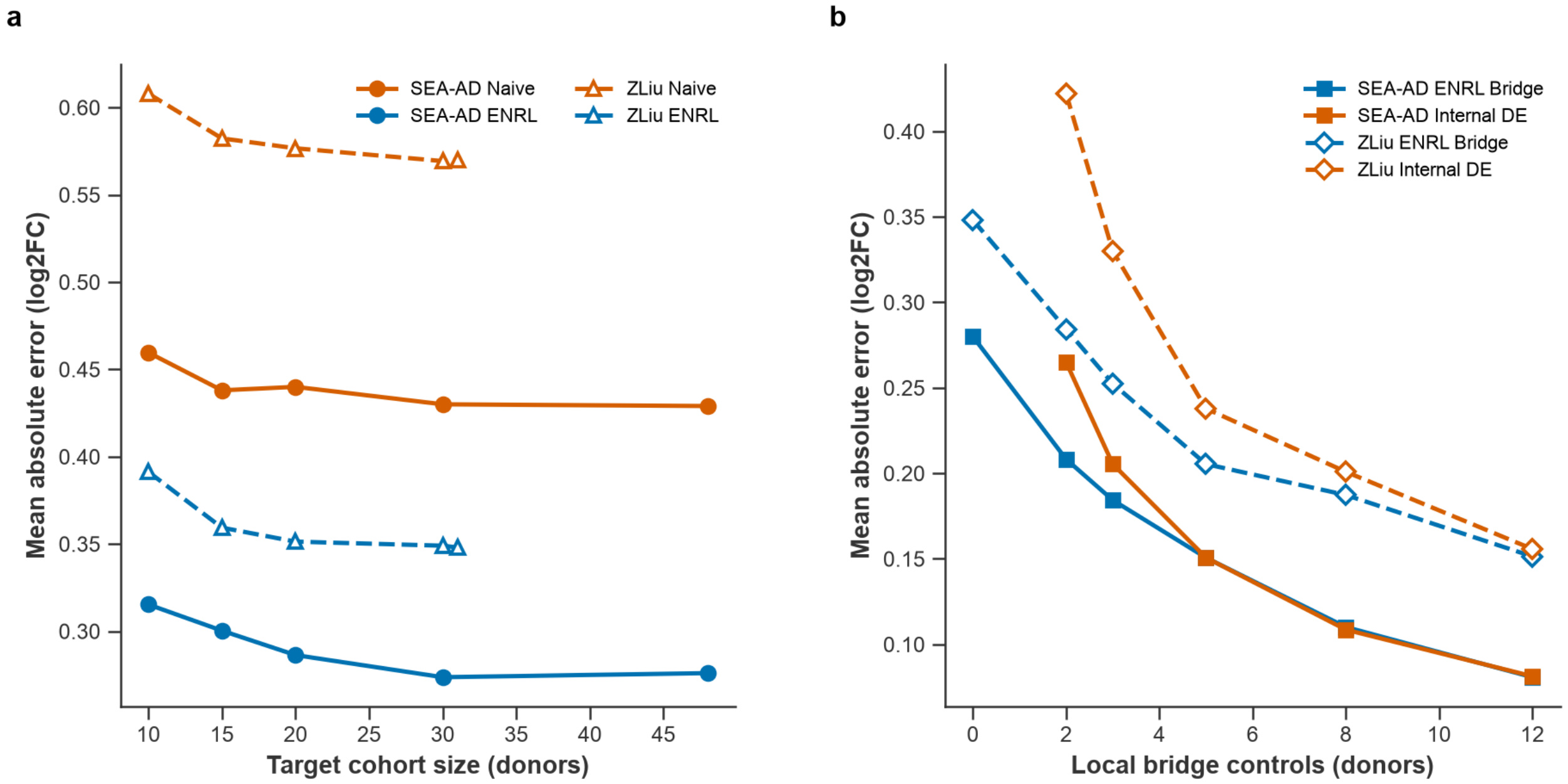

**Extended Data Fig. 5 | Small-sample control-free stability and adaptive minimal local control bridge. a**, Mean disease-effect MAE ($\log_2$FC; averaged across 3 random subsampling replicates per cohort size) from $n = 10$ to $n = 48$ target donors in SEA-AD DFC (solid lines, circles) and $n = 10$ to $n = 31$ in Liu et al. ('ZLiu') DLPFC (dashed lines, open triangles), comparing Naive external referencing (orange) against ENRL (blue; Supplementary Table S4a). **b**, Mean MAE across $m = 0$ to 12 local bridge controls comparing precision-weighted ENRL Bridge fusion (blue) against internal-only differential expression ('Internal DE', orange) in SEA-AD (solid squares) and Liu et al. (dashed diamonds; Supplementary Table S4c).

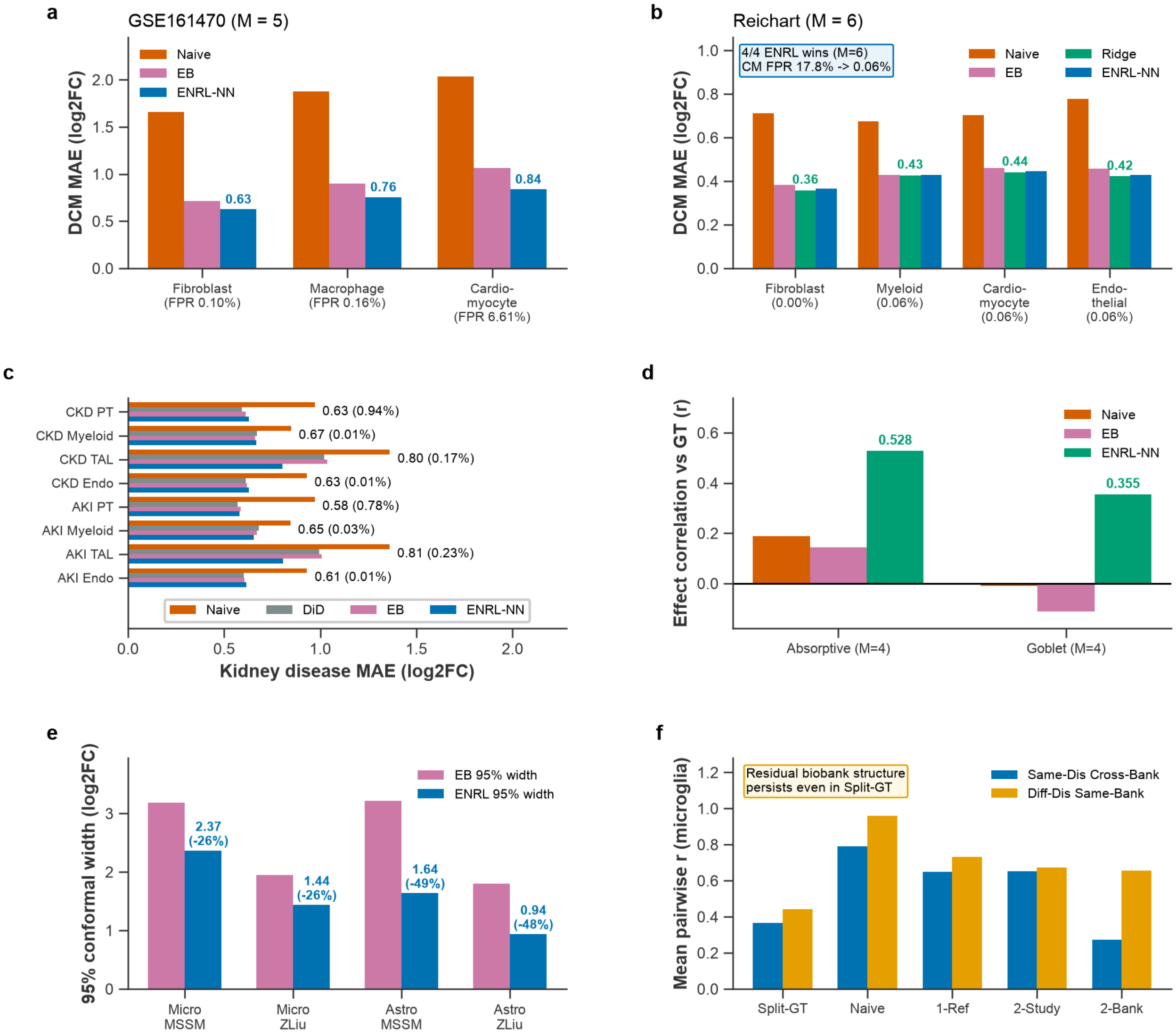

**Extended Data Fig. 6 | Multi-organ large-cohort and multi-biobank deep-dive validations.** **a**, Heart $M = 5$ (GSE161470) dilated cardiomyopathy MAE across Naive (orange), EB (pink) and ENRL-NN (blue), showing ENRL-NN null FPR on x-axis including the cardiomyocyte 6.61% caveat (Supplementary Table S11g). **b**, Large-cohort heart $M = 6$ (Reichart et al., 52 DCM and 18 ground-truth donors versus Selewa et al., $n = 3$ external controls) showing four-of-four ENRL gains across Naive (orange), EB (pink), linear ENRL-Ridge ('Ridge', teal, printed values) and ENRL-NN (blue), collapsing cardiomyocyte null FPR from 17.8% to 0.06% (x-axis parentheses; Supplementary Table S11q). **c**, Non-malignant kidney $M = 6$ (KPMP v1.5 CKD and AKI versus Stewart et al.): MAE across Naive, DiD, EB and ENRL-NN with ENRL-NN MAE and null FPR (0.01–0.94%) printed right (Supplementary Table S11r). **d**, Gut Assumption A2 rescue: effect correlation with ground truth ($r$) across absorptive and goblet epithelia ($M = 4$; Supplementary Table S11i). **e**, Deduplicated ROSMAP ($n = 324$) 95% conformal width compression (EB pink versus ENRL blue; complementing Fig. 2c; Supplementary Table S11e). **f**, Mean pairwise microglial correlation for same-disease cross-bank (blue) versus different-disease same-bank (gold) pairs across split-control ground truth and debiasing estimators (Supplementary Table S11f).

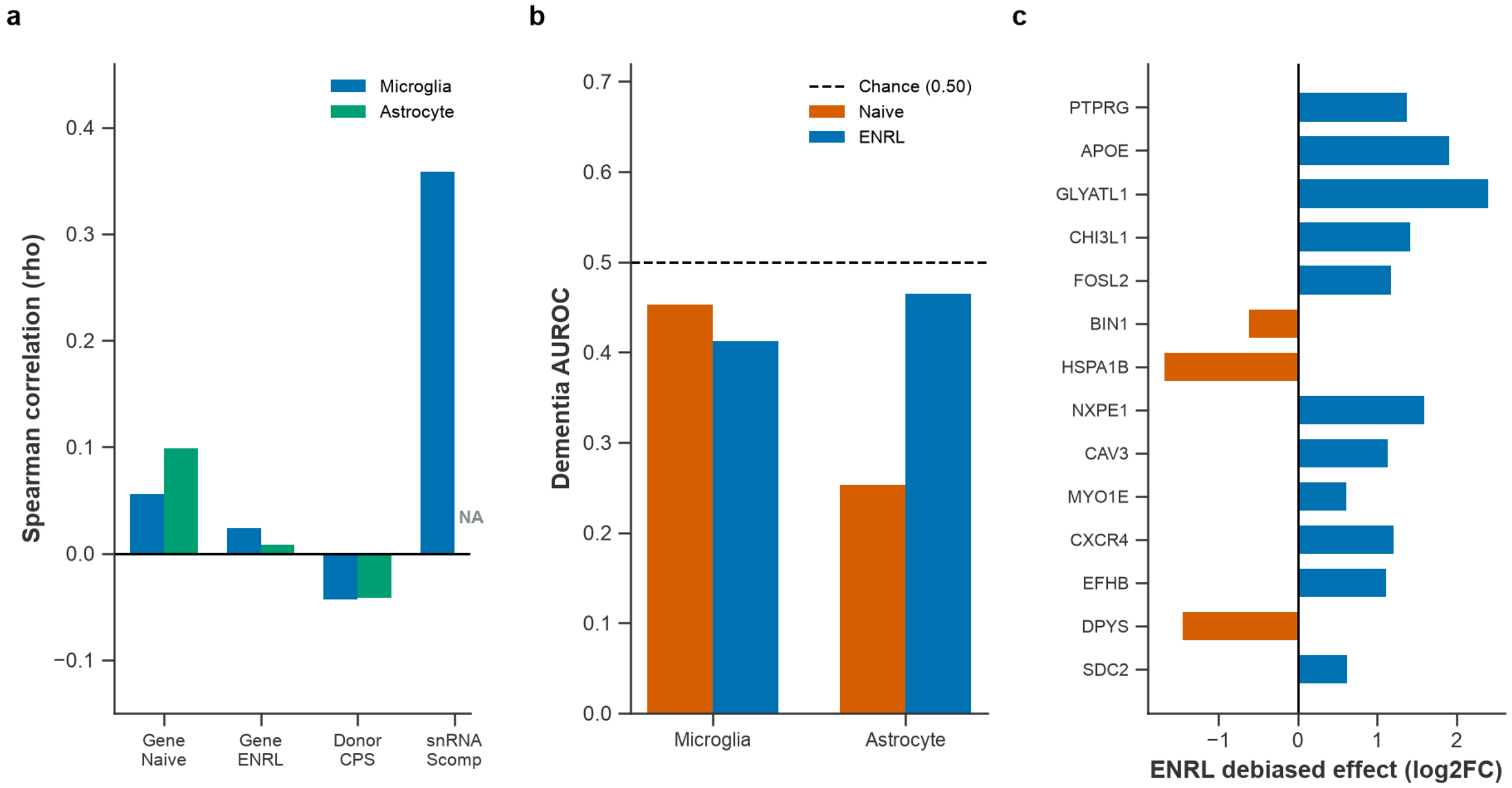

**Extended Data Fig. 7 | Spatial transcriptomics MERFISH clinical-null analysis and $S_0$-clean microglial discoveries.** **a**, Spearman correlation ($\rho$) on 180-gene SEA-AD middle temporal gyrus MERFISH ($n = 27$ donors) for gene-level Naive and ENRL effects, donor-level neuropathological-burden score ('Donor CPS') and snRNA compositional score ('snRNA Scomp'; 'NA' denotes uncomputed astrocytic 'Scomp') in microglia (blue) and astrocytes (teal; Supplementary Table S5b). **b**, Clinical dementia classification AUROC on 180-gene MERFISH for Naive (orange) and ENRL (blue; dashed line, 0.50 chance), showing no detectable separation of dementia diagnosis (0.41–0.47; Supplementary Table S5b). **c**, Top 14 expression-filtered $S_0$-clean microglial disease-effect estimates ($\log_2$FC; blue upregulated, orange downregulated) from control-free ENRL (Supplementary Table S2d; astrocytic top-200 list in Supplementary Table S2e).

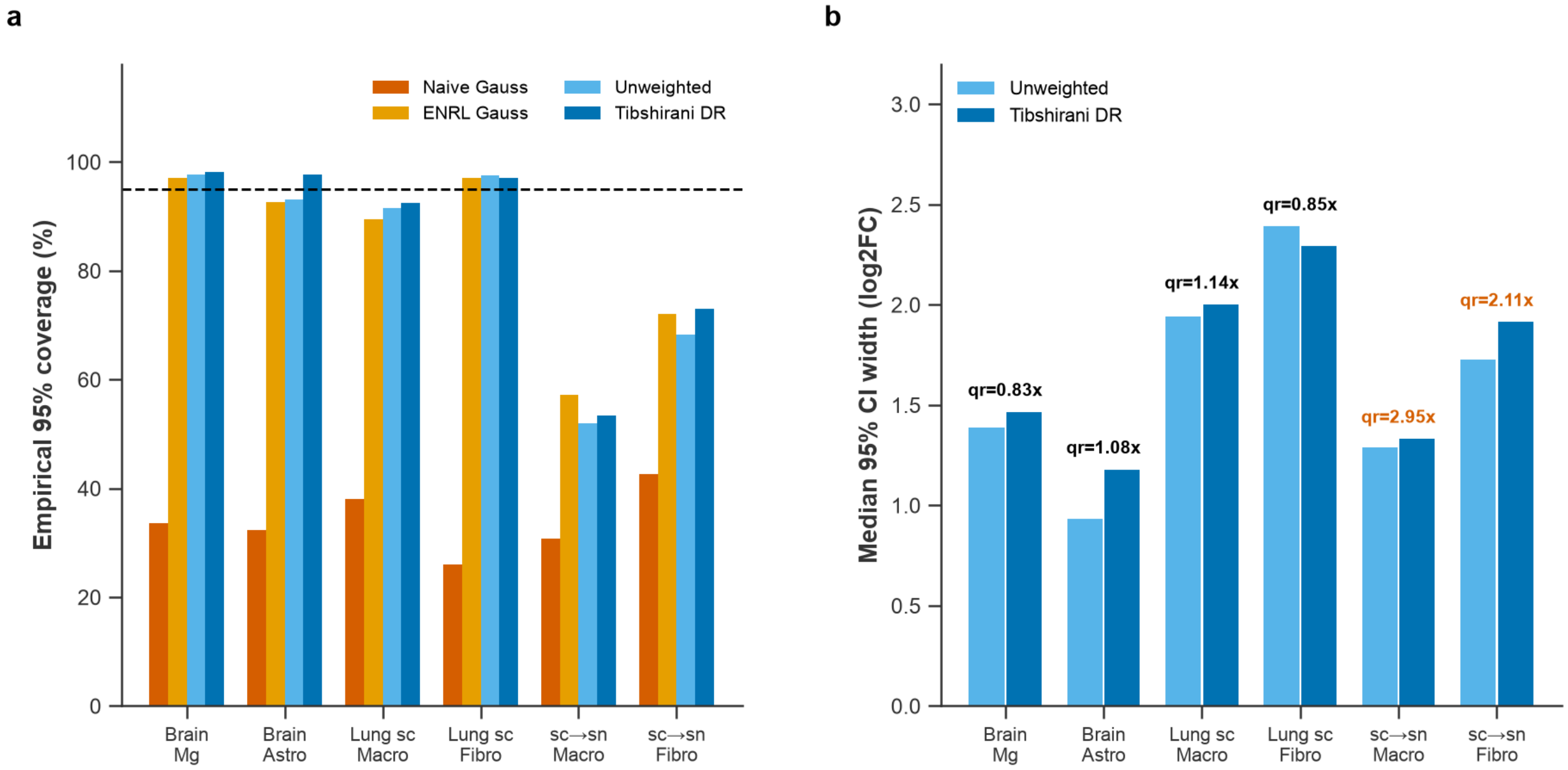

**Extended Data Fig. 8 | Multi-method conformal coverage and width decomposition across six human cohorts.** **a**, Empirical 95% interval coverage (dashed line, 95% nominal; expanding Fig. 3d) comparing Naive Gaussian (orange), ENRL Gaussian (gold), unweighted split conformal (sky-blue) and Tibshirani density-ratio weighted conformal ('Tibshirani DR', dark blue) across four same-protocol and two extreme cross-protocol ('sc->sn') tasks (Supplementary Table S8a). **b**, Median 95% conformal interval width ($\log_2$FC) for unweighted (sky-blue) and Tibshirani DR (dark blue) intervals, annotated with post hoc residual quantile ratios $q_r$ (black, same-protocol 0.83–1.14×; orange, cross-protocol 2.11–2.95×; Supplementary Table S8a).

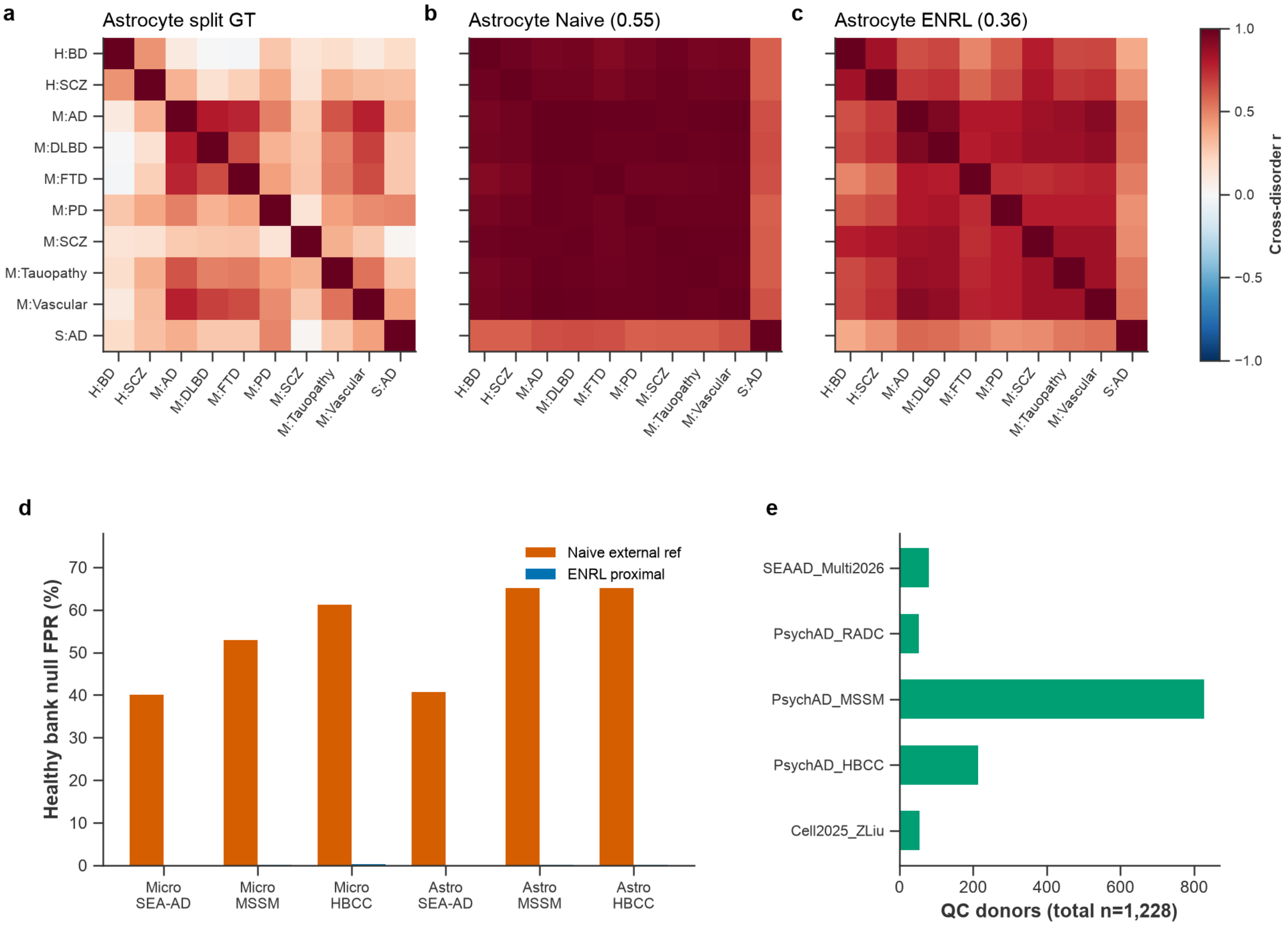

**Extended Data Fig. 9 | Astrocyte cross-disorder heatmaps, healthy brain-bank null calibration and 1,228-donor manifest.** **a–c**, Zero-centred ten-cohort astrocyte cross-disorder Pearson correlation matrices (RdBu scale, −1 to +1; complementing microglial Fig. 4a–c) across eight brain disorders (1,121 donors, 45 pairs): split-control ground truth (**a**), naive external Liu et al. ('ZLiu') referencing (**b**, MAE 0.55 $\log_2$FC) and ENRL (**c**, MAE 0.36; Supplementary Tables S9a,b). **d**, External healthy brain-bank biological-null false-positive rates (linear scale; complementing symlog Fig. 1b) comparing Naive (orange, 40–65%) against ENRL (blue, 0.0–0.22%) across SEA-AD, MSSM and HBCC microglia and astrocytes (Supplementary Table S9e). **e**, Deduplicated quality-controlled DFC donor counts across the five brain cohorts (total $n = 1,228$; Supplementary Table S9d).

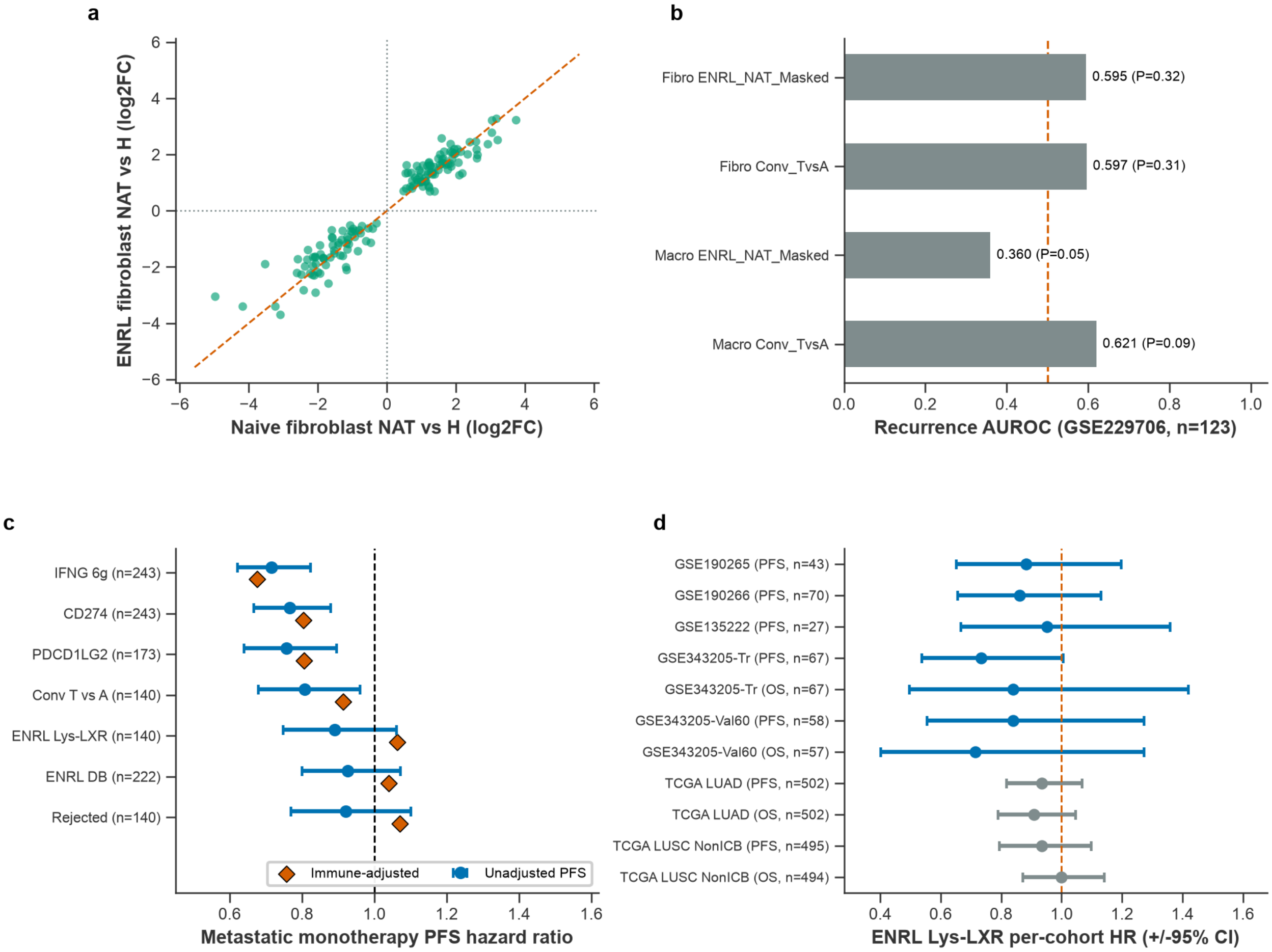

**Extended Data Fig. 10 | Fibroblast NAT candidates, surgical recurrence evaluation and NSCLC ICB survival forest plots.** **a**, Exploratory HLCA fibroblast NAT-masked candidate screen ($n = 145$ genes, teal; dashed orange diagonal, $y = x$; Supplementary Table S6b). **b**, Prespecified early-stage post-surgical LUAD recurrence AUROC (GSE229706, $n = 123$; dashed orange line, 0.50 chance) showing no statistically significant discrimination for ENRL NAT-masked or conventional T-versus-A macrophage and fibroblast programs (Supplementary Table S6e). **c**, Pooled metastatic NSCLC monotherapy progression-free survival hazard ratios (dashed line, HR = 1.0; $n = 140–243$) showing unadjusted HRs with 95% CIs (blue circles) and immune-adjusted HR point estimates (orange diamonds; Supplementary Table S6f). **d**, Per-cohort ENRL lysosomal–LXR hazard ratios with 95% CIs (dashed line, HR = 1.0) across seven ≥30%-covered NSCLC ICB cohorts (blue) and four non-ICB TCGA LUAD/LUSC endpoints (grey; Supplementary Table S6g).